\documentclass[sigconf, screen]{acmart}

\usepackage{soul}
\usepackage[T1]{fontenc} % allows clicking/copying urls with underscore 

\usepackage{colortbl}
\usepackage{graphicx}
\usepackage{multirow}

\usepackage{enumitem}
\setlist{leftmargin=4mm}

\AtBeginDocument{%
  }

\copyrightyear{2025}
\acmYear{2025}
\setcopyright{cc}
\setcctype{by}
\acmConference[ISCA '25]{Proceedings of the 52nd Annual International Symposium on Computer Architecture}{June 21--25, 2025}{Tokyo, Japan}
\acmBooktitle{Proceedings of the 52nd Annual International Symposium on Computer Architecture (ISCA '25), June 21--25, 2025, Tokyo, Japan}
\acmDOI{10.1145/3695053.3731034} \acmISBN{979-8-4007-1261-6/25/06}

\begin{document}

\title[SEAL: A Single-Event Architecture for In-Sensor Visual Localization]{SEAL: A Single-Event Architecture for \\In-Sensor Visual Localization} 

\author{Ryan Hou}
\orcid{0009-0007-6610-1049}
\affiliation{%
    \institution{University of Michigan}
    \city{Ann Arbor}
    \state{MI}
    \country{USA}
}
\affiliation{%
    \institution{University of Wisconsin-Madison}
    \city{Madison}
    \state{WI}
    \country{USA}
}
\email{rlhou@wisc.edu}

\author{Thomas Twomey}
\orcid{0009-0001-1779-7293}
\affiliation{%
    \institution{University of Michigan}
    \city{Ann Arbor}
    \state{MI}
    \country{USA}
}
\email{ttwomey@umich.edu}

\author{Vasileios Milionis}
\orcid{0009-0007-8118-4487}
\affiliation{%
    \institution{University of Wisconsin-Madison}
    \city{Madison}
    \state{WI}
    \country{USA}
}
\email{vmilionis@wisc.edu}

\author{Evangelos Dikopoulos}
\orcid{0000-0003-2160-2468}
\affiliation{%
    \institution{University of Michigan}
    \city{Ann Arbor}
    \state{MI}
    \country{USA}
}
\email{vangelis@umich.edu}

\author{Tianrui Ma}
\orcid{0000-0003-0894-6653}
\affiliation{%
    \institution{Institute of Computing Technology Chinese Academy of Sciences}
    \city{Beijing}
    \state{}
    \country{China}
}
\email{matianrui@ict.ac.cn}

\author{Yuhao Zhu}
\orcid{0000-0002-2802-0578}
\affiliation{%
    \institution{University of Rochester}
    \city{Rochester}
    \state{NY}
    \country{USA}
}
\email{yzhu@rochester.edu}

\author{Georgios Tzimpragos}
\orcid{0000-0002-0127-4703}
\affiliation{%
    \institution{University of Wisconsin-Madison}
    \city{Madison}
    \state{WI}
    \country{USA}
}
\email{tzimpragos@wisc.edu}

\begin{abstract}
Image sensors have low costs and broad applications, but the large data volume they generate can result in significant energy and latency overheads during data transfer, storage, and processing. This paper explores how shifting from traditional binary encoding to delay-based codes early on can address these inefficiencies, enabling keypoint detection and tracking \textit{within} digital pixel sensors. The result is \textsc{SEAL}, a \underline{S}ingle-\underline{E}vent \underline{A}rchitecture for In-Sensor \underline{L}ocalization. \textsc{SEAL} optimizes the entire pipeline between the pixel array and the sensor-processor interface by introducing a temporal processor co-designed with analog-to-time converters, followed by a custom heavily quantized frontend processor. Its implementation is fully digital, relying on off-the-shelf CMOS cells and EDA tools, and adheres to race logic's single-wire-per-variable and single-event-per-wire policies to maximize energy and area efficiency wherever possible. Our evaluation---combining analog and digital simulations, FPGA prototyping, and an end-to-end system analysis incorporating a host processor for visual inertial odometry (VIO) backend tasks---demonstrates a $16\text{--}61\times$ reduction in the latency of keypoint detection and tracking compared to software baselines running on the host processor, 
and a $7\times$ reduction in energy consumption  compared to a standard digital pixel sensor without processing capabilities. Meanwhile, \textsc{SEAL} preserves robust tracking accuracy: on the EuRoC dataset, the average root mean square absolute trajectory error decreases by 1.0~cm for HybVIO and increases by just 0.3~cm for VINS-Mono compared to their original implementations.
\end{abstract}

\begin{CCSXML}
<ccs2012>
   <concept>
       <concept_id>10010520.10010521</concept_id>
       <concept_desc>Computer systems organization~Architectures</concept_desc>
       <concept_significance>500</concept_significance>
       </concept>
   <concept>
       <concept_id>10010520.10010553.10010559</concept_id>
       <concept_desc>Computer systems organization~Sensors and actuators</concept_desc>
       <concept_significance>500</concept_significance>
       </concept>
   <concept>
       <concept_id>10010520.10010553.10010554</concept_id>
       <concept_desc>Computer systems organization~Robotics</concept_desc>
       <concept_significance>500</concept_significance>
       </concept>
   <concept>
       <concept_id>10010147.10010178.10010224</concept_id>
       <concept_desc>Computing methodologies~Computer vision</concept_desc>
       <concept_significance>500</concept_significance>
       </concept>
   <concept>
       <concept_id>10010583.10010662</concept_id>
       <concept_desc>Hardware~Power and energy</concept_desc>
       <concept_significance>500</concept_significance>
       </concept>
 </ccs2012>
\end{CCSXML}

\ccsdesc[500]{Computer systems organization~Architectures}
\ccsdesc[500]{Computer systems organization~Sensors and actuators}
\ccsdesc[500]{Computer systems organization~Robotics}
\ccsdesc[500]{Computing methodologies~Computer vision}
\ccsdesc[500]{Hardware~Power and energy}

\keywords{Image sensors, computer vision, AR/VR, robot sensing systems, in-sensor computing, race logic.}

\maketitle

\section{Introduction}
Image sensors, ubiquitous in modern devices from AR/VR headsets~\cite{apple-vision-pro} to robots~\cite{VI-localization-revisited_2019} and vehicles~\cite{tesla-data}, can produce data streams on the order of hundreds of megabytes per second~\cite{av-data-pwr-problem}. While processing this volume of data presents significant computational challenges, the communication overhead emerges as an equally critical bottleneck---particularly in terms of latency and energy efficiency. This is evident in the Mobile Industry Processor Interface (MIPI), where delays can exceed tens of milliseconds for high-resolution images~\cite{blisscam, mipi-latency}, constituting a significant portion of the time budget in latency-critical applications. Additionally, the energy required to transmit a single byte ($\sim$100~pJ) surpasses that for a multiply-accumulate operation on the same byte by two orders of magnitude~\cite{sensor-computing-arvr-frontier, computing-energy, in-sensor-arvr-power}. 

These constraints, coupled with downstream algorithms typically operating on extracted features rather than raw data, have sparked significant interest in in-sensor computing. In-sensor extraction of valuable information has been investigated using both analog and digital methods. Analog designs~\cite{leca, hogeye, redeye} leverage efficient multiply-accumulate operations to accelerate neural network execution but face known challenges in scalability (e.g., due to large and noisy analog components) and generalizability. Digital solutions, on the other hand, either require costly analog-to-digital converters (ADCs) and complex memory stacks~\cite{3d-in-sensor-compr, 3d-cis-dnn}, again hindering scalability, or rely on application-specific sampling techniques~\cite{blisscam}, limiting broader applicability. 

\begin{figure}[t]
    \centering
    \includegraphics[width=0.8\linewidth]{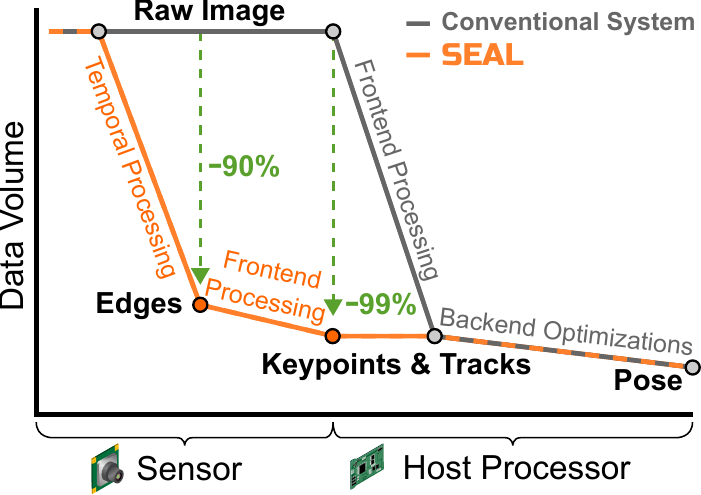}
    \caption{Data volume comparison between off/near-sensor visual localization (gray line) and the proposed \textsc{SEAL} approach (orange line). \textsc{SEAL} achieves data volume reduction in two phases: first, temporal processing driven by race logic generates denoised, binarized edge images from raw sensor data, achieving a 90\% reduction; second, the quantized binary implementation of keypoint detection and tracking (frontend processing) further compresses this data into keypoint positions and displacements, resulting in over 99\% reduction from the raw data volume.}
    \Description{Line chart comparing data volume across processing stages in a conventional visual localization system and the proposed SEAL system. The SEAL system sharply reduces data volume at the sensor by 90\% using temporal processing and further reduces it before being communicated to the host processor in the SEAL vision frontend, achieving over 99\% reduction in total.}
    \label{fig:data_volume}
\end{figure}

\begin{figure}[b]
    \centering
    \includegraphics[width=0.65\linewidth]{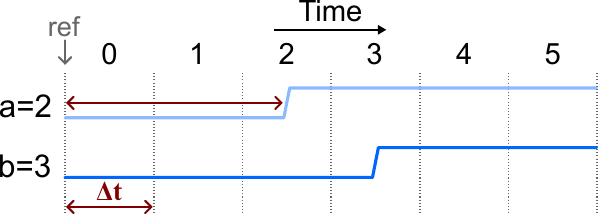}
    \caption{In race logic, values are encoded as \textit{delays}, with information represented by the timing of the $0 \rightarrow 1$ transition relative to a reference point. The $0 \rightarrow 1$ transition for $a$ occurs after 2 time units, $\Delta t$, so $a$ represents a value of 2. Similarly, the transition for $b$ occurs after 3 time units, meaning $b$ represents a value of 3. Regardless of the variable's value range and specific value, only a single wire per variable and a single event per wire per computation cycle are required.}
    \Description{Timing diagram showing race logic encoding where signals a and b transition from 0 to 1 after 2 and 3 time units relative to a reference point, respectively, representing values 2 and 3 as delays.}
    \label{fig:temp-signals}
\end{figure}

This work opens a new space for exploration between conventional analog and digital methods 
by introducing \textsc{SEAL}---a scalable \textbf{digital architecture} with \textbf{analog-like efficiency} for in-sensor visual localization~(Fig.~\ref{fig:data_volume}). The key to blending the strengths of digital and analog lies in a shift in encoding at the sensor output from binary to race logic’s delay-based representation~(Fig.~\ref{fig:temp-signals}). \textbf{Race logic}, a hybrid of analog and digital traits, encodes values as delays from a reference signal---an analog feature---while ensuring signals are strictly 0 or 1---a digital characteristic. Information is embedded in the timing of the~$0 \rightarrow 1$ transition~\cite{race-logic-isca14, boosted_race_trees_2019}.

\begin{figure}[t]
    \centering
    \includegraphics[width=0.8\linewidth]{ 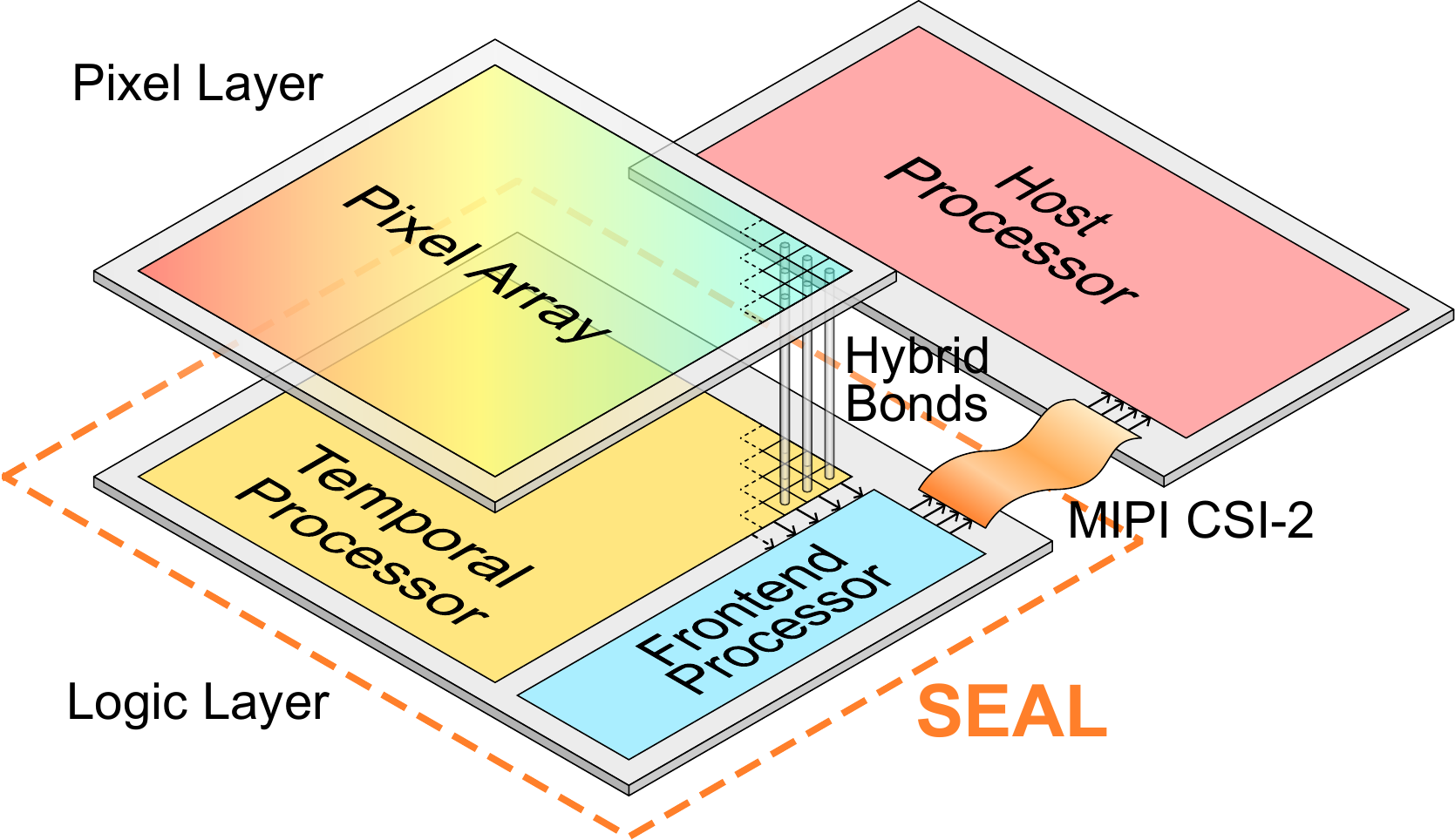}
    \caption{Light captured by photodiodes in the pixel array is converted into delay-coded signals by the proposed analog-to-time converters. These signals are processed in parallel for denoising and edge extraction in \textsc{SEAL}'s temporal processor~(Sec.~\ref{sec:temp}). The extracted binary edge data is then processed  by \textsc{SEAL}'s quantized frontend processor, which employs a vector-parallel pipeline architecture for in-sensor keypoint detection and tracking~(Sec.~\ref{sec:quant}).}
    \Description{3D illustration of SEAL’s system architecture consisting of a digital pixel sensor connected to the host processor via MIPI. Within the digital pixel sensor, the pixel array in the top pixel layer is connected via per-pixel hybrid bonds to the temporal processor placed in the logic layer below, where the SEAL frontend processor is colocated.}
    \label{fig:design_overview}
\end{figure}

\textsc{SEAL}'s use of time within the race logic paradigm enables high-speed \textbf{pixel-parallel} computation in a stacked digital pixel sensor~(DPS) architecture~(Fig.~\ref{fig:design_overview}). This is accomplished through several key advances (Sec.~\ref{sec:temp}). In summary, our system \textbf{(1)} introduces a new analog-to-time converter (ATC) that replaces conventional ADCs. This ATC converts pixel array outputs into digital delay-coded signals, rather than the standard weighted binary codes. The ATC is co-optimized with \textsc{SEAL}'s temporal processor to minimize area usage and energy consumption through timescale manipulation, adjustments to the unit delay length $\Delta t$ (Fig.~\ref{fig:temp-signals}), and the implementation of power gating techniques. For the \textbf{temporal processor} design, we exploit race logic’s minimal wire count, requiring only one wire per variable regardless of its value range (\textbf{single-wire-per-variable}), and low switching activity, with precisely one event per wire for any value (\textbf{single-event-per-wire}). This \textbf{(2)} enables data preprocessing, denoising and edge extraction, at maximum parallelism, again with minimal resource and energy costs. By extracting edges and collapsing the time dimension of delay-coded signals---converting them to binary without additional overhead---we \textbf{(3)} decrease data storage requirements from 10--14-bit SRAM per pixel \cite{adcs-4-cis, in-sensor-arvr-power} to 1 bit, resulting in over 90\% reduction in storage needs and associated costs compared to raw images (Fig.~\ref{fig:data_volume}).

After extracting the edge images 
and storing them in a pixel SRAM, \textsc{SEAL}’s \textbf{frontend processor} reads them column-wise for \textbf{vector-parallel pipelined} processing~(Sec.~\ref{sec:quant}). For keypoint detection and tracking, we use the Good Features to Track~(GFTT)~\cite{gftt} and pyramidal Lucas-Kanade~(LK) algorithms~\cite{pyramidal-lk}, both standard methods for visual localization~\cite{vio-p2-tutorial}. The binarized edges naturally~\textbf{(4)} condense the range of numerical representation in these algorithms, compared to raw data, which we further simplify by~\textbf{(5)} utilizing ternary derivatives and simplified filters. This results in a \textbf{heavily quantized} implementation that enables intra-column vector parallelism and minimal SRAM needs, achieving both high throughput and minimal latency. Data volume reduction exceeds ~99\% compared to raw images (Fig.~\ref{fig:data_volume}) because only keypoints and tracks are sent to the host processor.

To evaluate \text{SEAL}'s contributions, enumerated above, we perform a combination of detailed analog and cycle-accurate digital simulations at both the component and system levels, as well as FPGA prototyping on an Altera Arria 10 GX development kit~(Sec.~\ref{sec:eval}). At the component level, we characterize each processing block by analyzing its latency, energy consumption, and area in the TSMC 22~nm process. For system-wide validation, we process the \textsc{SEAL}-extracted data---keypoints and their respective tracks---on three host platforms with different characteristics: a Raspberry Pi 4~(RPi4), a mobile Intel Core i7 CPU, and an AMD Threadripper CPU. The host processors execute the HybVIO~\cite{hybvio} and VINS-Mono~\cite{vins-mono} frameworks on the EuRoC~\cite{euroc_mav} dataset to measure root mean square~(RMS) absolute trajectory error~(ATE). Our results show:
\begin{itemize}
    \item A $16\text{--}61\times$ reduction in keypoint detection and tracking latency, and a $1.5\text{--}2.4\times$ improvement in overall frame rate for HybVIO, depending on the host processor. This shifts the computational bottleneck of the localization pipeline to the backend---a significant development, as prior work~\cite{eudoxus} found frontend processing to account for up to 55\% of end-to-end latency in simultaneous localization and mapping (SLAM) and 83\% in VIO systems.
    \item A $7\times$ reduction in energy consumption for the image sensor, including overheads at the analog-digital and MIPI boundaries. This reduction accounts for processing in the \textsc{SEAL} implementation, while no processing is considered for the baseline image sensor. When comparing end-to-end energy consumption, including both frontend and backend components, \textsc{SEAL}’s frontend savings lead to a $1.5\times$ reduction in total energy consumption, with backend energy measured on an RPi4 host processor.
    \item An average RMS ATE of 16.5~cm (ranging from 6~cm to 29~cm) for HybVIO and 18.7~cm (from 9~cm to 34~cm) for VINS-Mono on the state-of-the-art EuRoC dataset. This is within $\pm 1$~cm difference on average compared to the original HybVIO and VINS-Mono algorithms running purely in software.
\end{itemize}

\noindent The \textsc{SEAL} simulation infrastructure is publicly available to support further experimentation by the community.\footnote{Code available at \url{https://github.com/Mad-PCLs/SEAL}.}

\section{Background \& Related Works}
\subsection{Visual Localization}
Visual localization, a foundational concept in computer vision, allows devices to determine their precise position and orientation within environments, much like how humans utilize visual inputs to navigate and recognize surroundings. This technology is essential for autonomous decision-making and environmental interaction in vehicles, drones, and robots~\cite{VI-localization-revisited_2019}, as well as for AR/tions~\cite{mono-VI-for-AR_2017} that integrate virtual and physical realms. 

\begin{figure*}[tt]
    \centering
    \includegraphics[width=1\linewidth]{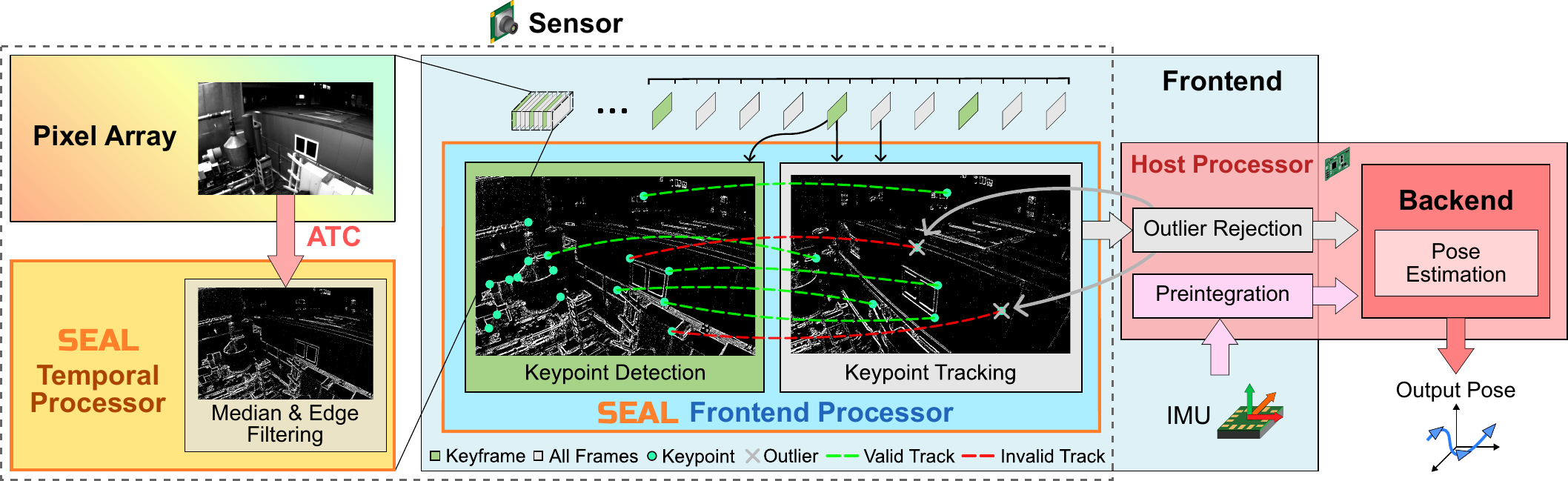}
    \caption{VIO pipeline consisting of a frontend and a backend. The frontend performs three main tasks: keypoint detection, keypoint tracking, and outlier rejection. Tracks highlighted in green indicate keypoints maintained in subsequent frames, while those in red denote outliers that are discarded. The backend uses the tracked keypoints and preintegrated IMU measurements to estimate the system's pose through non-linear optimization techniques or filtering methods. The proposed \textsc{SEAL} design integrates the pixel array, temporal processor, and frontend processor into a unified DPS architecture.}
    \Description{Diagram of the SEAL VIO pipeline, where an image is first captured by the pixel array which uses ATCs to generate race logic signals fed into the temporal processor. The temporal processor performs median and edge filtering before passing binarized edge images into the SEAL frontend for keypoint detection and tracking, followed by outlier rejection and backend pose estimation which are then performed off-sensor on the host processor.}
    \label{fig:draft_typical_VIO_pipeline}
\end{figure*}

From an algorithmic standpoint, visual localization involves detecting and tracking distinctive keypoints, necessary to estimate the system's pose. These keypoints, corners identified using FAST~\cite{fast_keypoint} or GFTT~\cite{gftt} algorithms, represent salient 3D landmarks. The pyramidal LK optical flow algorithm~\cite{lk-optical-flow, pyramidal-lk} is commonly used to track these keypoints across frames. To ensure accuracy, outliers in the keypoint tracks are rejected using RANSAC. Fig.~\ref{fig:draft_typical_VIO_pipeline} illustrates a complete localization pipeline, divided into frontend and backend components. This work focuses on the frontend, including a preprocessing stage for noise and edge filtering. Literature suggests that while the frontend's functionality is largely consistent across various backend tasks, it can significantly impact latency and energy consumption metrics, accounting for up to 83\% of the total latency and over 50\% of the total energy consumption in VIO applications~\cite{eudoxus, arch-av-asplos, robo-computing-fpga, robo-vis-soc-qirui, robovisio}.

\subsection{Localization Acceleration}
The vast design space of localization algorithms, coupled with their increasing complexity and diverse deployment scenarios, has spurred acceleration research for over a decade. Table~\ref{table:localization_acceleration} summarizes recent efforts focusing on frontend, backend, or both components.

\begin{table}[t]
    \centering
    \caption{Selected works on visual localization acceleration.}
    \vspace{-1mm}
    \resizebox{0.9\columnwidth}{!}{%
    \begin{tabular}{|l|l|c|c|c|}
    \hline
    \textbf{Architecture} & \textbf{Tech.} & \textbf{In-Sensor} & \textbf{Frontend} & \textbf{Backend} \\ \hline
    Navion \cite{navion} & ASIC & $\times$  & \checkmark & \checkmark \\ \hline
    Eudoxus \cite{eudoxus}  & FPGA & $\times$ & \checkmark & \checkmark \\ \hline
    Archytas \cite{archytas} & FPGA & $\times$ & $\times$ &  \checkmark \\ \hline
    Orianna \cite{orianna} & FPGA & $\times$ & $\times$ &  \checkmark \\ \hline
    CICC'22 \cite{fpga-robo-cicc} & FPGA & $\times$ & $\times$ & \checkmark \\ \hline
    ASPLOS'18 \cite{arch-av-asplos} & ASIC & $\times$ & \checkmark & $\times$  \\ \hline
    RoboVisio \cite{robovisio} & ASIC & $\times$ & \checkmark & $\times$  \\ \hline
    \rowcolor[HTML]{EFEFEF}
    \textsc{\textbf{SEAL}} & ASIC & \checkmark & \checkmark & $\times$ \\ \hline
    \end{tabular}
    }
    \label{table:localization_acceleration}
\end{table}

Frontend accelerators, implemented as both ASICs and FPGAs, have been developed for tasks such as keypoint detection~\cite{surf-acc-isscc13, harris-fpga, robovisio}, descriptor extraction~\cite{fpga-orb-icfpt17, vlsi20-orb, fpga-orb-electronics22, fpl-multilevel-orb, sensors18-fpga-fast}, and optical flow estimation~\cite{xilinx-lk-optical-flow, fpga-optical-flow-journal, lk-horn-schunk-fpga, 6d-vision-jssc, robovisio}. These accelerators typically leverage task-level parallelism and on-chip memory optimization techniques within dataflow architectures to handle large volumes of sensor data and meet low latency requirements. Backend acceleration efforts~\cite{archytas, orianna, pi-ba, supernova} have concentrated on solving nonlinear optimization problems for pose estimation, with architectures that exploit matrix operation properties and sparsity patterns. Lastly, some solutions~\cite{eudoxus, cnn-slam-isscc, autopilot} have taken a holistic approach, such as the ASIC Navion~\cite{navion} for VIO acceleration in nano-drones. It targets both frontend and backend processing by integrating the above techniques with custom data compression.

These solutions certainly offer improvements over embedded CPUs and GPUs, but they still assume that the accelerator is near the sensor rather than within. While this placement may be acceptable for tasks requiring the fusion of multiple sensor data, frontend acceleration does not---and ideally should not---adhere to this practice. Frontend acceleration necessitates closer proximity to, or integration within the sensor itself, to minimize data transfer latency and energy consumption~\cite{mipi-latency, sensor-computing-arvr-frontier, computing-energy, eudoxus}. The \textsc{SEAL} architecture introduced here addresses this unique need in the visual localization pipeline, which existing accelerators have yet to meet, while being fully compatible with backend implementations such as HybVIO and VINS-Mono.

\subsection{Computational Image Sensors}
Previous in-sensor computing efforts have proposed application-specific approaches that typically rely on analog-domain processing. For instance, BlissCam~\cite{blisscam} optimizes near-eye AR/VR imaging through learned sparse sampling, taking advantage of the largely static background around the eye through analog eventification. LeCA~\cite{leca} jointly trains an analog-domain encoder alongside a downstream algorithm to perform compressive in-sensor encoding with minimal accuracy loss. RedEye~\cite{redeye} introduces an analog convolutional image sensor that executes ConvNet layers directly within the sensor, reducing analog readout overhead. 

Our proposed approach shares the fundamental goal of reducing costs associated with sensor interfacing~(e.g., ADC), data movement~(e.g., over MIPI), and memory usage~(e.g., SRAM on DPS and DRAM on the host processor) with these solutions. However, it differs in several key aspects: at the \textit{application} level, we target the generic vision frontend of localization algorithms, rather than domain-specific inference; at the \textit{implementation} level, our solution reduces both analog-to-digital and sensor-to-processor interface costs while maintaining a fully digital processing approach; at the \textit{architecture} level, we introduce a mixed Race-Boolean logic design that combines the advantages of both paradigms, achieving higher resource and energy efficiency through single-wire-per-variable and single-event-per-wire policies.

\subsection{Race Logic}
\begin{figure}[b]
    \centering
    \includegraphics[width=1\linewidth]{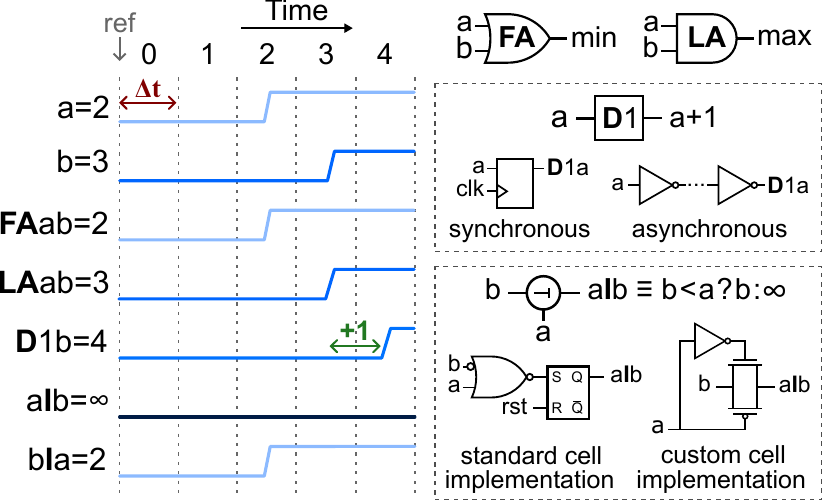}
    \caption{The fundamental operations in race logic are First Arrival (FA), Last Arrival (LA), Delay (D), and Inhibit (I). Values are encoded as delays, with each unit delay, $\Delta t$, corresponding to a clock period in synchronous implementations. In this encoding scheme, smaller values correspond to shorter delays and larger values to longer delays, making FA act as the min operator, LA as max, D as increment, and I as threshold. Implementing these operations in hardware requires only basic components: OR and AND gates, flip-flops, and augmented SR latches. Prior research has suggested even more efficient implementations of the latter two using current-starved inverters~\cite{10.1145/2897937.2898019} and pass gates~\cite{boosted_race_trees_2019}.}
    \Description{Figure showing race logic operations including First Arrival, Last Arrival, Delay, and Inhibit, with timing diagrams demonstrating these operations on delay-encoded values alongside example hardware implementations of these operations. Delay can be implemented both synchronously with flip-flops or asynchronously with inverter chains, while inhibit can be implemented both with standard cells or custom cells.}
    \label{fig:race_logic}
\end{figure}

The core principle of race logic lies in encoding values as temporal delays relative to a reference point; a value is represented by the time at which a signal transitions from 0 to 1. Computations are realized through the temporal interactions of signals propagating within the race logic circuit. The fundamental temporal operations---First Arrival (FA), Last Arrival (LA), Delay (D), and Inhibit (I)---implement the \textit{min}, \textit{max}, \textit{increment}, and \textit{threshold} operators, respectively, under the assumption that shorter delays correspond to smaller values and longer delays to larger values. These operators form a complete set for realizing any invariant and causal function over the domain of positive integers and infinity~\cite{8416835, smith2022temporalcomputerorganization}\footnote{If synchrony is not required, the domain can be continuous instead of discretized.} and can be implemented using CMOS standard cells (Fig.~\ref{fig:race_logic}).

Previous work has explored race logic’s potential for accelerating sequence alignment~\cite{race-logic-isca14} and classification with decision tree ensembles~\cite{boosted_race_trees_2019}. Other studies have also highlighted connections to brain-inspired computing~\cite{8416835}, demonstrated race logic's utility for scaling pulse-based single flux quantum computing~\cite{sfq-temporal, xsfq}, and proposed time-domain approximations to enable common linear algebra operations~\cite{temporal-conv}. To the best of our knowledge, \text{SEAL} is the first end-to-end digital in-sensor architecture to support generic visual localization. It is also only the second temporal design, after race trees~\cite{boosted_race_trees_2019}, to blend race and Boolean logic without additional conversion costs. Unlike race trees, \text{SEAL} not only targets sensor integration but also presents a specific implementation of ATCs that is co-optimized with the remaining circuitry. Additionally, \text{SEAL} is, as far as we are aware, the first temporal architecture to be combined and evaluated within a full system, rather than as a standalone accelerator.

\section{Temporal Processor Architecture}
\label{sec:temp}
\textsc{SEAL}'s temporal processor enables pixel-parallel digital computation for high-speed processing, suitable for applications with rapid motion. It consists of three main components: analog-to-time converters, which replace conventional analog-to-digital converters~(Sec.~\ref{sec:ATC}), a temporal median filter for denoising~(Sec.~\ref{sec:median}), and a temporal edge extractor (Sec.~\ref{sec:edges}). The design does not affect data quality~(Sec.~\ref{sec:eval}), while reducing data volume by over 90\% compared to raw images~(Fig.~\ref{fig:data_volume}) by transmitting only edge data. Synthesis results reveal that a Boolean implementation would have resulted in significant resource and energy overheads across all three components. Meanwhile, \textsc{SEAL}'s race logic implementation takes $23.4\times$ fewer gates and $22.7\times$ less energy than its Boolean counterpart. We integrate \textsc{SEAL} into a stacked DPS architecture that performs per-pixel signal conversion and processing. This pixel-parallel design exposes all pixels simultaneously, inherently synchronizing temporal processing across the sensor array and enabling a global shutter---crucial for visual localization systems, as it eliminates rolling shutter distortions that can significantly degrade accuracy. No changes are required for \textsc{SEAL}'s integration to the top 4-transistor active pixel sensor (4T APS) array, which is standard in current image sensors.

\subsection{Analog-to-Time Conversion}
\label{sec:ATC}
\begin{figure}[t]
    \centering
    \includegraphics[width=0.8\linewidth]{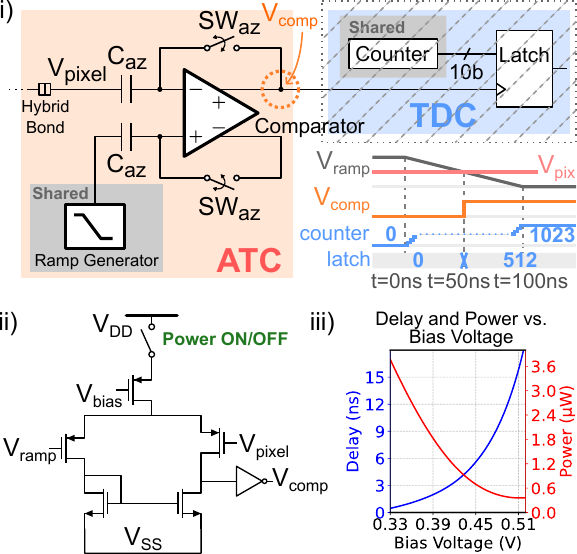}
    \caption{Panel i: SS-ADC design including ATC and TDC components. Because race logic directly operates on delay-coded data, the TDC component can be removed in the proposed temporal processor design. In this case, data are taken from the highlighted $V_{comp}$ node. Panel ii: Schematic of the proposed comparator design, featuring power-gating and a positive feedback loop to reduce delay. Panel iii: Trade-off between delay and power as a function of bias voltage for the proposed comparator. The design was developed using Cadence Virtuoso and simulated with Cadence Spectre X in the TSMC 28~nm process.}
    \Description{Three-part figure showing: i) an SS-ADC circuit with ATC and TDC components, where the ATC consists of auto-zero capacitor and switches, a shared ramp generator to generate a reference signal, and a comparator, and the TDC consists of a shared counter connected to a per-pixel latch, ii) a schematic of the proposed power-gated comparator with positive feedback, and iii) a graph of delay and power versus bias voltage for the comparator design.}
    \label{fig:ATC}
\end{figure}

The pixel array in the top layer of the DPS (Fig.~\ref{fig:design_overview}) converts photons captured by the photodiodes into voltage signals. Within a traditional DPS, these signals are passed through hybrid bonds to single-slope ADCs (SS-ADCs). The SS-ADCs perform the conversion from analog to digital binary in two steps: analog-to-time conversion (ATC) and time-to-digital conversion (TDC) (Fig.~\ref{fig:ATC}~i). 

The ATC relies on a ramp generator, which produces a monotonically decreasing voltage ramp, and a comparator, which compares this ramp with the sampled pixel voltage. The beginning of the voltage ramp serves as an initial reference point, and the time at which the pixel voltage matches the ramp value marks an event. This process encodes the pixel voltage---corresponding to the captured light intensity---into a delay. The TDC processes this delay using a counter and a latch. The counter starts counting from the initial reference point at the beginning of the conversion process. When the comparator flips, the counter value is stored in the latch, converting the delay into a digital value. 

Following this breakdown of the ADC, the idea here is to eliminate the TDC component, unnecessary for temporal processing with race logic. Unlike Boolean logic, which requires full digital conversion, race logic operates directly on delay-coded events---the same type of output produced by the ATC (Fig.~\ref{fig:ATC}~i).
Removing the TDC (global counter and latch) simplifies the analog-to-digital interface and creates new opportunities for co-optimization. These benefits are evident in asynchronous race logic~\cite{10.1145/2897937.2898019}, where inverter chains replace flip-flops for implementing the Delay operator, reducing clocking needs. Synchronization among race logic delay-coded signals is achieved through a shared ramp function, similar to how counters are synchronized in ADCs.

\subsubsection{ATC-race logic circuitry co-optimization}
The output type of a standard ATC design matches the input type of race logic circuits. However, it may not yield optimal designs. The number of inverters in an inverter chain~\cite{10.1145/2897937.2898019} is determined by the delay of each inverter and the length of the delay unit, $\Delta t$. To reduce the number of inverters required, either the inverters must operate more slowly, or  $\Delta t$ must be reduced. Slowing down the inverters can be achieved by lowering their bias voltage. Alternatively, shortening $\Delta t$ requires both the ramp generator and the comparator to operate faster. Here, we focus on the comparator (Fig.~\ref{fig:ATC} ii), as ramp generators in pixel-parallel implementations are shared across ADC/ATC arrays, making their cost less critical. Fig.~\ref{fig:ATC}~iii shows the relationship between delay and power as a function of bias voltage for the comparator.
    
\begin{figure}[t]
    \centering
    \includegraphics[width=0.9\linewidth]{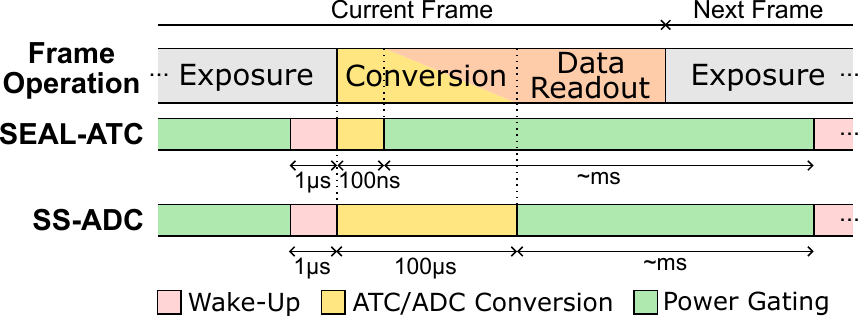}
    \caption{Timeline of SEAL-ATC and SS-ADC operations. Near the end of each frame's exposure, both the ATC and ADC circuits enter a wake-up phase, during which they are powered on for conversion. Once the conversion is complete, the circuits are power-gated to minimize power consumption.}
    \Description{Timeline comparing SEAL-ATC and SS-ADC frame operations, showing shorter conversion time and earlier power gating in SEAL-ATC, with wake-up, conversion, and readout phases marked. Wake-up times for both designs are around 1 microsecond, whereas the ATC conversion of the SEAL-ATC is much shorter at 100 nanoseconds compared to the 100 microsecond conversion time of the SS-ADC.}
    \label{fig:timeline}
\end{figure}

Increasing the comparator's bias voltage (slowing down the circuit, as it includes a PMOS bias transistor) reduces power consumption, whereas decreasing the bias voltage (as is the case here to speed up the comparator) increases power consumption. However, even with higher power consumption in the latter case, the energy consumption can still be significantly lower compared to that of a typical ADC design. The key insight is that a faster, more power-intensive comparator is paired with a faster ramp generator. This results in a steeper ramp slope, effectively compressing the timeline. Consequently, the comparator needs to remain active for a much shorter duration---on the order of tens to hundreds of $n$s in this case, compared to tens to hundreds of $\mu$s in traditional designs. 

We leverage this insight to enhance our ATC design (Fig.~\ref{fig:ATC} ii) with a common power-gating mechanism: a switch that disconnects the supply voltage to the comparator when it is not needed. 
A timeline illustrating the comparator's on/off states, along with its wake-up and shut-down times, is shown in Fig.~\ref{fig:timeline}. Table~\ref{tab:ssadc_vs_sealatc} provides a comparison of energy metrics.

\begin{table}[ht]
    \centering
    \caption{Comparison between a conventional SS-ADC and the proposed ATC, operating on 100~µs and 100~ns timelines, respectively. The frame size assumed is $752 \times 480$, typical for localization datasets. Results were obtained using Cadence Spectre X in the TSMC 28~nm process.}
    \begin{tabular}{|l|l|c|}
    \hline
    \textbf{Metric} & \textbf{SS-ADC} & \cellcolor[HTML]{EFEFEF} \textbf{\textsc{SEAL} ATC} \\ \hline
    Energy/pixel/frame & $28.4~pJ$ & $6.75~pJ$ \\ \hline
    Energy/frame & $10.3~\mu J$ & $2.44~\mu J$  \\ \hline
    \end{tabular}
    \label{tab:ssadc_vs_sealatc}
\end{table}

\subsection{Temporal Data Denoising}
\label{sec:median}
Data denoising is a standard preprocessing step aimed at reducing the impact of sensor noise on image quality and subsequent analysis. This noise can obscure true image features, such as edges~(particularly in the case of salt-and-pepper and Gaussian noise), making it difficult to distinguish between real image details and noise artifacts, especially in low-light conditions.

\begin{figure}[ht]
    \centering
    \includegraphics[width=0.99\linewidth]{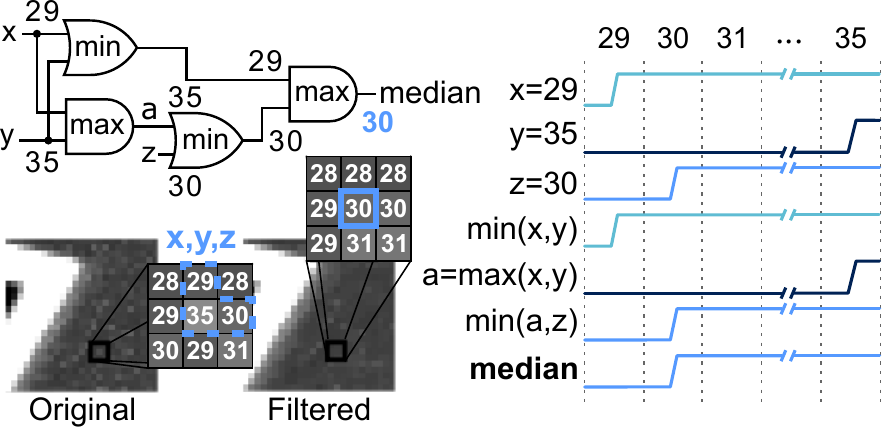}
    \caption{Circuit implementation and filtering results of a three-pixel race logic median filter. The computed median value, 30, is assigned to pixel $y$.}
    \Description{Diagram and timing traces showing a three-pixel race logic median filter that computes the median of input delays x=29, y=35, and z=30, assigning the result, 30, to the output at pixel y. Median filter circuit implementation consists of 2 min operators (OR gates) and 2 max operators (AND gates).}
    \label{fig:median}
\end{figure}

Median filtering smooths out random fluctuations in an image by replacing each pixel value with the median of its neighboring pixels within a specified window size using a sliding window approach. The median is computed through a sorting process. In our implementation, we employ a truncated bitonic sorter, which is particularly suitable for race logic as it relies solely on $min$ and $max$ functions. Fig.~\ref{fig:median} demonstrates this design for a filter window spanning three pixels and shows the resulting image quality both before and after applying the filter.

Increasing the filter window size from our baseline of three to five pixels (arranged in a cross pattern) produces a smoother image and increases sparsity (Table~\ref{tab:median}). However, the larger filter does not consistently improve overall system accuracy and comes with higher hardware costs, resulting in gate counts of 4 and 8 for the three- and five-pixel temporal implementations, respectively. Energy consumption is estimated at 2.5~fJ and 5.4~fJ per pixel per frame for these implementations.

\begin{table}[ht]
\caption{Effect of median filter size (three vs. five) on edge image sparsity, defined as the ratio of 1s to 0s after edge extraction. HybVIO accuracy is averaged over the EuRoC sequences. The edge threshold is fixed ($N=17$), with all other algorithm components unchanged.}

\begin{tabular}{|l|l|l|l|}
\hline
\textbf{Filter Size} & \textbf{None} & \textbf{3 Pixels} & \textbf{5 Pixels} \\ \hline
\textbf{RMSE}        & 16.3~$cm$          & 14.5~$cm$                & 15.1~$cm$                \\ \hline
\textbf{Sparsity}    & 19.1\%        & 17.9\%               & 17.4\%              \\ \hline
\end{tabular}
\label{tab:median}
\end{table}

For comparison, a Boolean implementation, assuming a standard 10-bit ADC resolution~\cite{adcs-4-cis}, demands significantly higher resources, with 250 gates (or $25.4~\mu m^2$) required for three-pixel windows and 790 gates (or $220.4~\mu m^2$) for five-pixel windows, based on synthesis results obtained using Synopsys Design Compiler in the TSMC 22~nm process. These figures come close to or exceed the common pixel area of DPS designs from recent literature, ranging from $4~\mu m^2$ to $50~\mu m^2$~\cite{dps-69um, meta-stacked-sensor-iedm, trends-cis, dps-4.0-hdr, cis-gs-480fps, cis-bsi-2.2}. Energy consumption is estimated at 0.2~pJ and 1.1~pJ per pixel per frame, respectively.

\subsection{Temporal Edge Extraction}
\label{sec:edges}

\begin{figure}[t]
    \centering
    \includegraphics[width=0.8\linewidth]{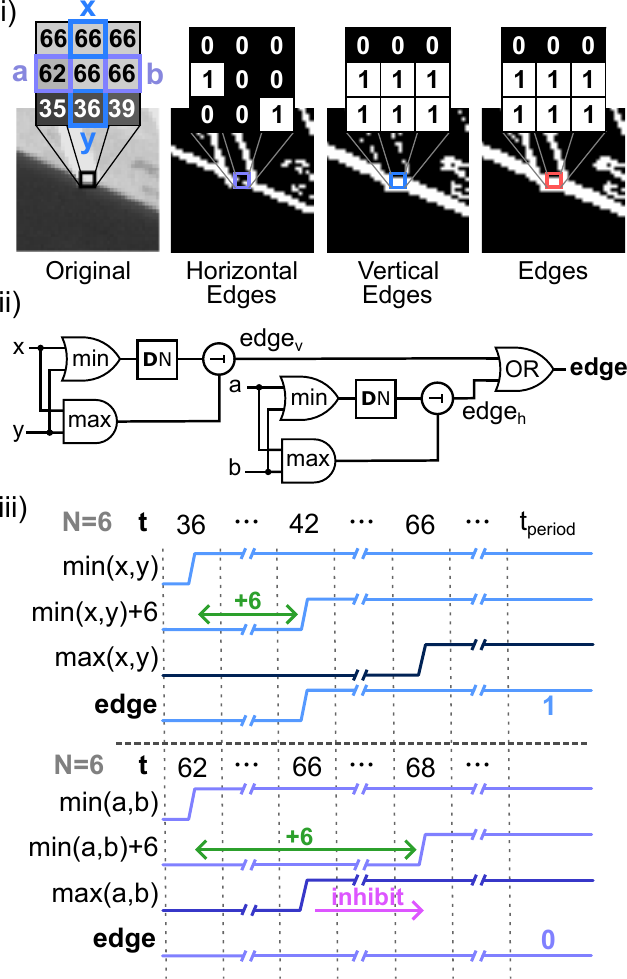}
    \vspace{-1.5mm}
    \caption{Panel~i: Example of the proposed edge filter operation. Panel~ii: Circuit implementation using race logic. Panel~iii: Waveform illustration. Both horizontal and vertical edges are detected. At the end of the race logic operation, the computed horizontal and vertical edge values are merged and latched into a 1-bit per-pixel SRAM cell.}
    \Description{Three-part figure showing edge detection using race logic: i) example pixel values and resulting horizontal, vertical, and combined edge maps, where horizontal edges operates on the immediate left and right pixels of a center pixel and the vertical edges operate on the immediate top and bottom pixels of a center pixel, ii) circuit diagram of the edge filter consisting of the horizontal and vertical edge filters, each edge filter consists of a min and a max operator which orders the two pixels and adds a delay of N to the smaller value, the delayed smaller value is then compared to the max via an inhibit operator, and iii) timing waveforms illustrating edge detection of race logic codes and inhibition behavior.}
    \label{fig:edges}
\end{figure}

The next stage in the \textsc{SEAL} pipeline is edge extraction, which further reduces data volume (Fig.~\ref{fig:data_volume}) without losing useful information. Edges provide sufficient structural detail for keypoint detectors to identify corners and trackers to follow them---the primary targets of algorithms like FAST~\cite{fast_keypoint}, GFTT~\cite{gftt}, and LK optical flow~\cite{lk-optical-flow}.

We consider a pixel part of an edge if it experiences a spatial intensity change with a magnitude greater than a threshold $N$. Given pixel values $a$ and $b$, an edge is present if $|a - b| > N$.  In our implementation, where pixel intensity is represented as a delay, the threshold $N$ is similarly mapped to a delay, enabling computation through race logic. To avoid direct subtraction between $a$ and $b$, we reformulate the edge condition as $max(a, b) > min(a, b) + N$, which aligns with race logic's native min, max, and increment operations. 

To implement the conditional part of the expression, we use the \text{Inhibit}~(threshold) operator, with $max(a, b)$ as the inhibiting signal and $min(a, b) + N$ as the data signal. According to the definition of Inhibit, its output is a temporal signal that toggles to indicate an edge when $min(a, b) + N$ arrives before $max(a, b)$. Accuracy results show that the temporal part of this information adds minimal value, thus we simplify by collapsing the time dimension (translating $\infty$ to 1'b0 and $\neg\infty$ to 1'b1) and storing only 1-bit per pixel.

Fig.~\ref{fig:edges} illustrates the proposed race logic circuit and the resulting image after edge extraction on the denoised output of the temporal median filter~(Sec.~\ref{sec:median}) with $N=6$. The hardware implementation demands 19 gates for asynchronous operation, with the delay unit $\Delta t$ set equal to a \text{4-inverter} delay~($\sim$1~ns), and consumes 15.1~fJ of energy per pixel per frame. In comparison, a Boolean implementation requires 289 logic gates~(or $93.8~\mu m^2$), exceeding~(similar to the Boolean implementation of the median filter) the pixel size of modern image sensors and consuming 0.2~pJ of energy per frame.
 
For simplicity, we keep $N$ fixed in our designs. Introducing a variable edge threshold---e.g., by adjusting the voltage ramp duration through modification of the ramp generator's bias voltage---could potentially improve accuracy, as shown in Table~\ref{tab:edge-threshold}. 
However, such circuit optimizations are beyond the scope of this paper.

\section{Frontend Processor Architecture}
\label{sec:quant}
\textsc{SEAL}'s frontend processor consumes the edge data produced by the temporal processor (Sec.~\ref{sec:temp}) to perform keypoint detection using GFTT and tracking with pyramidal LK optical flow. The temporal processor already reduces data volume by 90\% compared to raw data, lowering MIPI communication costs. Bringing the frontend computation into the sensor, rather than using an out-of-sensor accelerator, boosts data volume reduction to >99\% and minimizes DRAM requirements~(and associated latency) for the host processor.

\begin{figure}[t]
    \centering
    \includegraphics[width=0.92\linewidth]{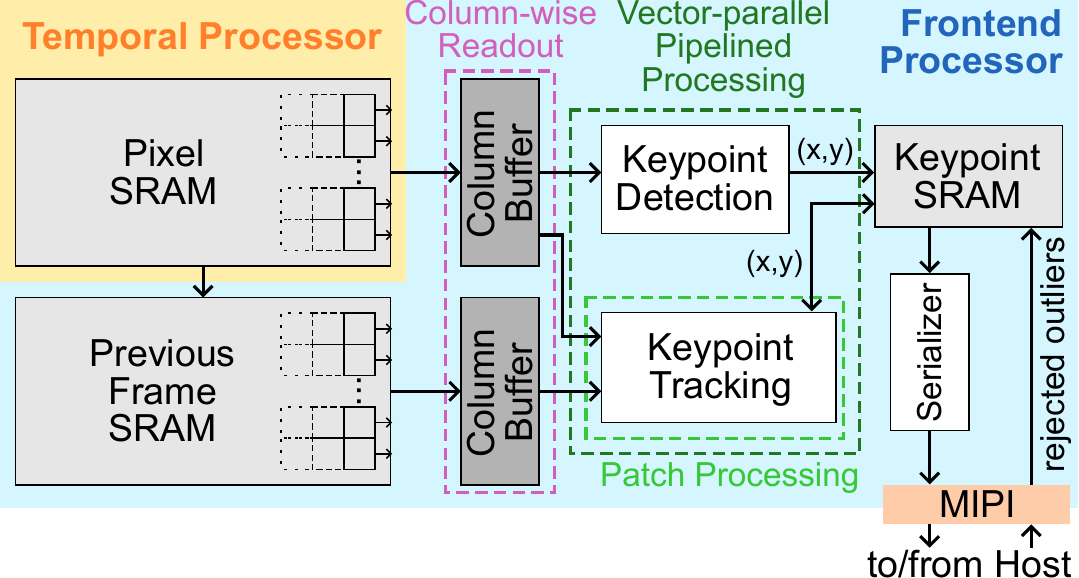}
    \vspace{-1mm}
    \caption{ The \textsc{SEAL} frontend processor consists of a keypoint detection module (Sec.~\ref{sec:GFTT}), which implements the GFTT algorithm, and a keypoint tracking module (Sec.~\ref{sec:lk_optical_flow}), which implements the pyramidal LK optical flow algorithm. Edge data for the current and previous frames are read column-wise from the corresponding SRAMs. Processing occurs in parallel within each column and in a pipelined manner across columns for keypoint detection. 
    For keypoint tracking, the readout is column-wise, but within the boundaries of a patch. As with keypoint detection, processing is carried out in a vector-parallel pipelined manner.}
    \Description{Architecture diagram of the SEAL frontend processor showing current frame pixel SRAM and previous frame SRAMs feeding column-wise into the keypoint detection (GFTT) and tracking (pyramidal LK optical flow) pipeline, with vector-parallel pipelined processing of the pixels while communicating keypoints and tracks to a keypoint SRAM. The processor communicates via the MIPI interface with the host processor, sending out serialized keypoints and tracks while receiving rejected outliers.}
    \label{fig:frontend-arch}
\end{figure}

Fig.~\ref{fig:frontend-arch} presents an overview of the proposed architecture, in which input data are streamed into the GFTT module from the pixel SRAM in a column-wise fashion. Keypoint detection is performed in parallel within each column and in a pipelined manner across columns (Sec.~\ref{sec:GFTT}). Synthesis results indicate that such parallelism would be infeasible without targeted optimizations, due to the substantial area requirements. We demonstrate that this is attainable---enabling orders-of-magnitude speed improvements with minimal area overhead---by substituting 8-bit GFTT inputs with 1-bit edge data and employing smaller, lower-precision filters.

The detected keypoints from the current frame are stored in a dedicated keypoint SRAM. In the subsequent frame, these stored keypoints are retrieved to compute the temporal gradients between the current and previous frames, alongside the spatial gradients of the previous frame, as required by the LK optical flow algorithm (Sec.~\ref{sec:lk_optical_flow}). While both spatial and temporal gradients could, in principle, be reused by storing precomputed values in a separate SRAM, our analysis shows that recomputing them is more efficient in terms of both energy and area. To support the tracking of larger displacements, the proposed architecture incorporates an optical flow pyramid, again deploying aggressive quantization techniques and smaller-sized filters to decrease SRAM usage and increase parallelism.

\subsection{Keypoint Detection}
\label{sec:GFTT}
The GFTT algorithm detects keypoints in images, particularly corners, by calculating the spatial gradients in local regions around pixels. These gradients measure the change in intensity in the horizontal ($I_x$) and vertical ($I_y$) directions. Unlike edge detection, which primarily focuses on gradient magnitude, corner detection considers both the magnitude and direction of these gradients. This distinction is captured in the construction of the GFTT covariance matrix $M$, which encapsulates the distribution of intensity change in a $3\times3$ window $W$ centered around each pixel. The matrix $M$ is calculated as follows:

\begin{displaymath}
    \mathbf{M} = \sum_{W}
    \begin{bmatrix}
    I_x^2 & I_x \cdot I_y \\
    I_x \cdot I_y & I_y^2
    \end{bmatrix}
\end{displaymath}

The eigenvalues of $M$ characterize the types of image regions. In flat regions, both eigenvalues are small; in edge regions, one eigenvalue is large while the other remains small; and in corner regions, both eigenvalues are large. To detect corners, the GFTT algorithm identifies regions where the minimum eigenvalue ($\lambda_{\text{min}}$) is large, indicating significant intensity variations in all directions within the window.

Calculating $\lambda_{min}$ can be computationally expensive as it involves complex operations such as the square root. This difficulty is evidenced in the keypoint detection acceleration literature~\cite{orb-soc-slam-fpga, eslam, fpga-orb-icfpt17, fpga-orb-electronics22, vlsi20-orb, fpl-multilevel-orb}, where simpler but less precise methods like FAST are commonly adopted. Instead of compromising accuracy, we prioritize GFTT and address its computational complexity through multi-level quantization. This involves using 1-bit edge inputs (Sec.~\ref{sec:gftt-edge}) and a ternary derivative (Sec.~\ref{sec:ternary_sobel}), simplifying its implementation.

For a sensor resolution of $752 \times 480$, the proposed vector-parallel processing unit occupies $137.1~\mu m^2$, or $0.7\%$ of the pixel array area assuming a pixel size of $5~\mu\text{m}$. It consumes $0.4~\text{pJ}$ of energy per pixel per frame and completes detection for the entire frame in under $760$ frontend processor cycles. 
In comparison, an 8-bit vector-parallel GFTT implementation would occupy $5\text{,}397.3~\mu m^2$, making it $39.4\times$ larger than the proposed design and equal to $28\%$ of the pixel array area. It would also consume $139.1~\text{pJ}$ per frame, which is over $300\times$ higher than our solution. A non-vector-parallel version of this GFTT processing unit would reduce hardware requirements but result in significantly higher per-frame latency, exceeding $752 \times 480 = 360\text{,}960$ cycles---approximately $480\times$ the number of cycles required by SEAL’s GFTT accelerator. 

\begin{figure}[t]
    \centering
    \includegraphics[width=0.85\linewidth]{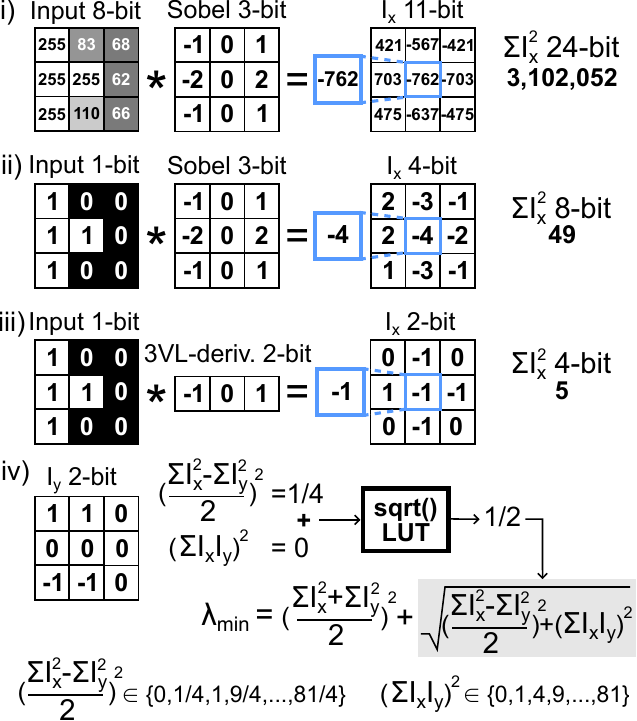}
    \vspace{-1mm}
    \caption{Panel~i: Standard GFTT spatial derivative with 24 bits per element in the covariance matrix $M$. Panel~ii: GFTT applied to 1-bit edge data. Using 1-bit edges instead of 8-bit inputs reduces the bit width required to store the $\Sigma I_x^2$ term in $M$ to 8 bits (Sec.~\ref{sec:gftt-edge}). Panel~iii: GFTT applied to 1-bit edge data with a ternary 2-bit derivative, replacing the 3-bit Sobel filter (Sec.~\ref{sec:ternary_sobel}). This results in a reduced representation of 4 bits, with $\Sigma I_x^2$ and $\Sigma I_y^2$ as integers ranging from 0 to 9. Panel~iv: Reducing the resolution of $I_x$ and $I_y$ from 11 bits to 2 bits limits the number of possible values for the product terms. This restricted range (10 possible values) enables the use of a 100-entry lookup table (LUT) for square root calculations. Zero padding is applied during the filtering process.}
    \Description{Four-part figure showing different GFTT kernel quantizations using original 8-bit input data to 1-bit input data and ternary kernels resulting in lower-bit output derivatives, reducing gradient term bit-width and enabling a LUT-based implementation for efficient eigenvalue computation.}
    \label{fig:gftt_opt}
\end{figure}

\subsubsection{Edge data inputs}
\label{sec:gftt-edge}
In a reference GFTT implementation with 8-bit input data, each element of the covariance matrix \( M \) is represented using a 24-bit integer (Fig.~\ref{fig:gftt_opt}~i). However, computing $\lambda_{\text{min}}$ involves non-integer operations that require costly floating-point arithmetic. As a more hardware-friendly alternative, we assume a 16-bit fixed-point (16b FXP) GFTT processing unit as the baseline.

Transitioning from the 16-bit baseline to the proposed implementation, which operates on 1-bit edge data from the temporal processor, yields a 70$\times$ reduction in energy consumption and a 5$\times$ reduction in area (Table~\ref{tab:gftt_comp}). These energy savings arise from both reduced resource requirements and the inherent sparsity of active edge pixels. We find that
only $5\text{--}30\%$ of pixels are non-zero, resulting in significantly lower switching activity. For the VIO task, simulation results using the HybVIO framework on the EuRoC dataset show an average error reduction of 3~cm—improving from 17.5~cm~(baseline, 8-bit data) to 14.5~cm~(\textsc{SEAL}, 1-bit edge data).

\subsubsection{Ternary derivative}
\label{sec:ternary_sobel}
We replace the Sobel filter, used in the original implementation, with a ternary (3VL) derivative (Fig.~\ref{fig:gftt_opt}~iii). The Sobel filter produces values in the range $[-4, 4]$ when convolved with a binary edge image, as its kernel values range from~\mbox{$-2$} to $2$. This requires 4-bit wide gradients. The ternary derivative replaces the standard kernels with the 1D vectors $[-1 \; 0 \; 1]$ and $[-1 \; 0 \; 1]^T$. The resulting gradients are within the range $[-1, 1]$, enabling representation with 2 bits. Consequently, each element of $M$ is represented with 4 bits. 

This quantization reduces the representation space, enabling \textsc{SEAL} to perform square root operations with a look-up table featuring 100 entries (Fig.~\ref{fig:gftt_opt}~iv). Table~\ref{tab:gftt_comp} provides accuracy and implementation results, comparing both against a baseline solution and the implementation described in Sec.~\ref{sec:gftt-edge}.  

\begin{table}[h]
\centering
    \caption{Accuracy (averaged across EuRoC sequences running on HybVIO) and implementation results for the baseline---floating-point (FP) and 16-bit fixed-point (16b FXP) implementations---and two proposed GFTT implementations. Energy and area results were obtained using Synopsys Design Compiler and PrimeTime PX in the TSMC 22~nm process. Energy consumption is evaluated as energy per pixel per frame. Accuracy is measured on a static edge threshold ($N = 17$), with all other algorithm components kept unchanged.}

\begin{tabular}{|c|cc|cc|}
\hline
                                   & \multicolumn{2}{c|}{\textbf{Baseline}}               & \multicolumn{2}{c|}{\cellcolor[HTML]{EFEFEF}\textbf{SEAL}}                                                                                                                                                                                             \\ \cline{2-5} 
\multirow{-2}{*}{\textbf{Metrics}} & \multicolumn{1}{c|}{\textbf{FP}} & \textbf{16b FXP}  & \multicolumn{1}{c|}{\textbf{\begin{tabular}[c]{@{}c@{}}Edges \\ (Sec.~\ref{sec:gftt-edge})\end{tabular}}} & \textbf{\begin{tabular}[c]{@{}c@{}}3VL-deriv. \\ (Sec.~\ref{sec:ternary_sobel})\end{tabular}} \\ \hline
\multicolumn{1}{|c|}{\textbf{RMSE}}   & \multicolumn{1}{c|}{17.5 $cm$} & 17.6 $cm$       & \multicolumn{1}{c|}{14.5 $cm$} & 17.2 $cm$ \\ \hline
\multicolumn{1}{|c|}{\textbf{Energy}} & \multicolumn{1}{c|}{-}         & 139.1 $pJ$      & \multicolumn{1}{c|}{2.0 $pJ$}  & 0.4 $pJ$  \\ \hline
\multicolumn{1}{|c|}{\textbf{Area}}     & \multicolumn{1}{c|}{-}         & 5,397 $\mu m^2$ & \multicolumn{1}{c|}{992 $\mu m^2$}  & \multicolumn{1}{c|}{\rule{0pt}{2.3ex}137 $\mu m^2$} \\ \hline

\end{tabular}
\label{tab:gftt_comp}
\end{table}

\subsection{Keypoint Tracking}
\label{sec:lk_optical_flow}
The LK optical flow algorithm tracks keypoints across images by computing spatial gradients ($I_x$, $I_y$) and temporal gradients ($I_t$). Unlike GFTT, which also computes spatial gradients, the operational window $W$ in this case is significantly larger, typically ranging from $13\times13$ to $31\times31$. It also applies specifically to keypoints, rather than all pixels in the image. Considering this, we read out only the data belonging to such windows, or \textit{patches}, for processing. From an implementation perspective, this means that instead of activating all rows of the SRAM for a full-column readout, we drive just the rows required by the patch.

\begin{figure}[t]
    \centering
    \includegraphics[width=0.9\linewidth]{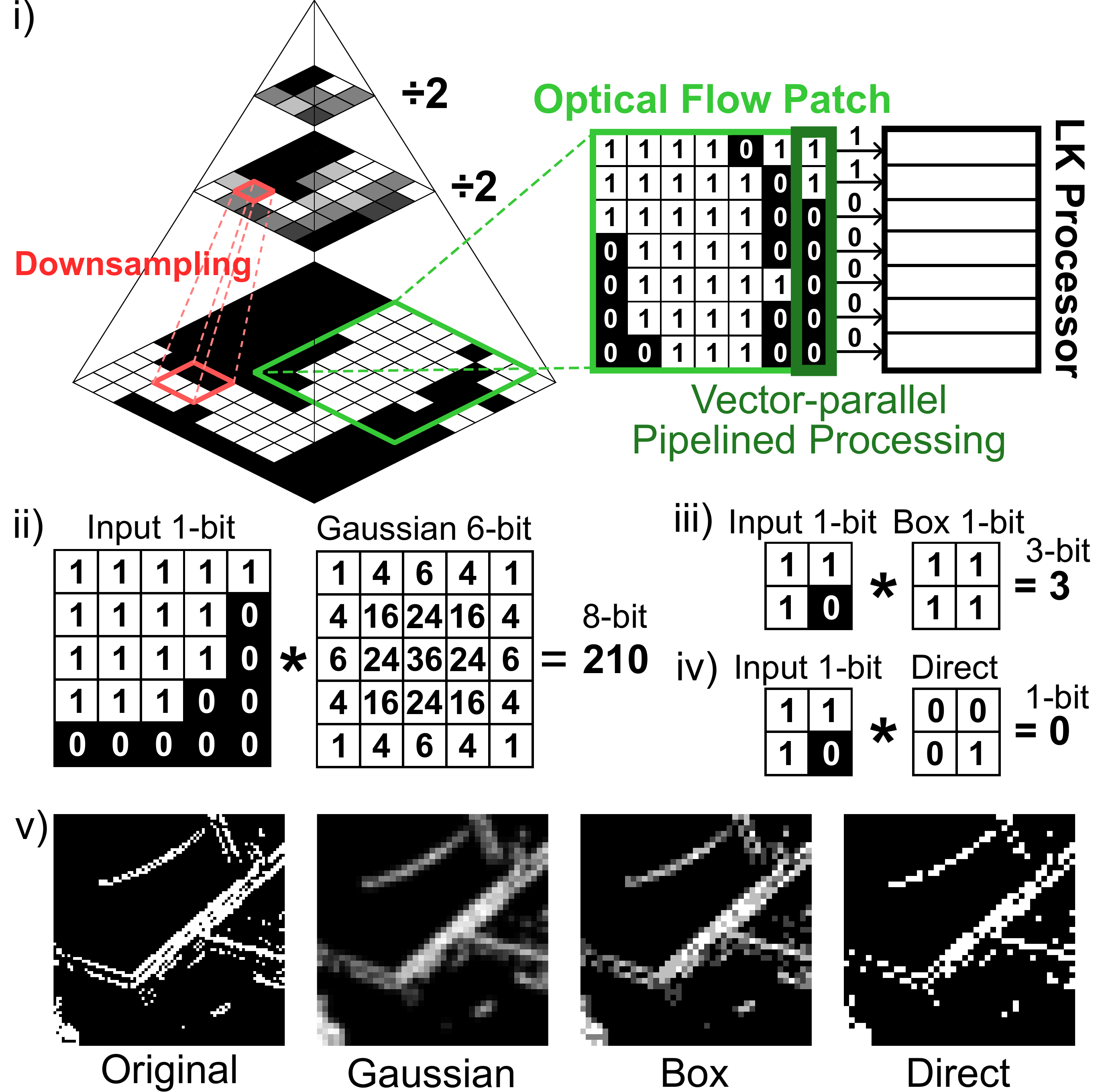}
    \caption{Panel~i: A three-level LK scale pyramid. Data is read from patches centered on detected keypoints and processed in a vector-parallel pipeline. Downsampling filters operate with a stride of 2. Panel~ii: Standard $5\times 5$ Gaussian filter applied to 1-bit edge data for downsampling, increasing the per-pixel bit width from 1 to 8 bits.  Panel~iii: Adopted $2\times 2$ Box filter applied to 1-bit edge data for downsampling, resulting in 3 bits per pixel. Panel~iv: Aggressive direct sampling that eliminates storage overhead by selecting a single pixel value without blurring during downsampling. Panel~v: Demonstration of the three downsampling techniques. Among these techniques, Box filtering provides the best balance between accuracy and resource efficiency.}
    \Description{Five-part figure showing i) a three-level LK scale pyramid with patch-based vector-parallel processing, ii-iv) comparisons of three downsampling methods—Gaussian, Box, and Direct—applied to 1-bit edge data and their resulting output bit-width, and v) comparison of an unfiltered image along with the same image using the three downsampling methods.}
    \label{fig:pyramidal-lk}
\end{figure}

\subsubsection{Recomputing gradients}
\label{sec:recomp}
Although storing the spatial gradients computed by GFTT in SRAM for reuse by the LK algorithm is an option, recomputing them proves more advantageous. This is because: (1) processing frequency: unlike GFTT, which is applied only to keyframes (detecting new keypoints in every frame is unnecessary), the LK algorithm processes all frames to continuously track keypoint movements; (2) implementation efficiency: storing spatial gradients incurs a $3\times$ storage overhead compared to the pixel SRAM; and (3) temporal gradient: preserving spatial gradients does not eliminate the need to store the previous frame, as this is still required for temporal gradient computation.

Opportunities to reuse temporal gradients are also present. Between iterations, patch locations often shift minimally, leading to significant overlap with patches from previous iterations. However, as with spatial gradient reuse, the storage cost outweighs the benefits of recomputation. This is especially true for edge images, where storing temporal gradients requires $2\times$ the storage capacity of the original pixel data. For all gradient computations, we deploy the same quantization methods as in keypoint detection (Sec.~\ref{sec:GFTT}).

\subsubsection{Pyramid downsampling \& quantization}
\label{sec:lk_pyramid}
The LK pyramidal algorithm enhances keypoint tracking through a multi-scale approach that handles large pixel displacements between frames (Fig.~\ref{fig:pyramidal-lk}~i). Starting with a three-level image pyramid, where each level is downsampled to half the resolution of the previous one, the algorithm begins estimation at the coarsest level where large motions are more easily captured. The process then iteratively refines the flow estimate by using each level's result as an initial guess for the next finer level, selecting new image patches around these estimates until reaching the base level with full resolution.

During the pyramid construction, a $5\times5$ Gaussian filter is typically applied to suppress noise and prevent aliasing. This blurring operation transforms our 1-bit edge representation into 8-bit values~(Fig.~\ref{fig:pyramidal-lk}~ii), increasing storage requirements. Although each pyramid level contains progressively fewer pixels ($1/4$ of the previous level), the transition from 1 bit per pixel (edge image before the Gaussian filter) to 8 bits per pixel (edge image after the Gaussian filter) means that the first downsampled level, for example, requires 2$\times$ the storage of the edge frame.

Our implementation adopts a $2\times2$ Box filter (Fig.~\ref{fig:pyramidal-lk}~iii) as an alternative to the $5\times5$ Gaussian filter. This reduces SRAM requirements from 8 to 3 bits per pixel while maintaining comparable accuracy~($\sim$1~cm variation for both HybVIO and VINS-Mono). Similar SRAM savings could be achieved by quantizing the outputs of the Gaussian filter; however, the Box filter requires fewer operations. Additionally, \textsc{SEAL}'s vector-parallel processing within patches enables SRAM reuse, allowing a single SRAM to serve all pyramid layers instead of requiring three separate ones. This parallelism supports on-the-fly recalculation of pyramid levels, eliminating the need for storing and accessing precomputed values. In contrast, sequential pixel processing would introduce a latency bottleneck during frame-wide downsampling without parallelization.

We also investigate an aggressive optimization strategy that eliminates SRAM overheads by directly sampling a single pixel from each $2\times2$ Box window (Fig.~\ref{fig:pyramidal-lk}~iv). This method preserves the original 1-bit per pixel representation, but it degrades the localization accuracy by over $2.5$~cm compared to previous approaches. Table~\ref{tab:lk_comp} summarizes our comparative results.

\begin{table}[h]
\centering
    \caption{Accuracy (averaged across EuRoC sequences running on HybVIO) and implementation results for the baseline---floating-point (FP) and 16-bit fixed-point (16b FXP) implementations using denoised edge data (Table~\ref{tab:gftt_comp})---and two proposed LK implementations, all using the same baseline GFTT.}
\resizebox{\columnwidth}{!}{%

\begin{tabular}{|c|cc|cc|}
\hline
                                   & \multicolumn{2}{c|}{\textbf{Baseline}}               & \multicolumn{2}{c|}{\cellcolor[HTML]{EFEFEF}\textbf{SEAL}}                                                                                                                                                                                             \\ \cline{2-5} 
\multirow{-2}{*}{\textbf{Metrics}} & \multicolumn{1}{c|}{\textbf{FP}} & \textbf{16b FXP}  & \multicolumn{1}{c|}{\textbf{\begin{tabular}[c]{@{}c@{}}S\&T Gradients\\ (Sec.~\ref{sec:recomp})\end{tabular}}} & \textbf{\begin{tabular}[c]{@{}c@{}}Box Filter \\ (Sec.~\ref{sec:lk_pyramid})\end{tabular}} \\ \hline

 \multicolumn{1}{|c|}{\textbf{RMSE}}   & \multicolumn{1}{c|}{14.5 $cm$} & 14.6 $cm$  & \multicolumn{1}{c|}{16.9 $cm$} & 16.8 $cm$  \\ \hline
\multicolumn{1}{|c|}{\textbf{Energy}} & \multicolumn{1}{c|}{-}  &  72.9 $pJ$  & \multicolumn{1}{c|}{ 51.6 $pJ$} & 9.3 $pJ$ \\ \hline
\multicolumn{1}{|c|}{\textbf{Area}} & \multicolumn{1}{c|}{-}               & 84,917 $\mu m^2$ & \multicolumn{1}{c|}{ 52,981 $\mu m^2$} & \multicolumn{1}{c|}{\rule{0pt}{2.3ex} 21,341 $\mu m^2$} \\ \hline
\end{tabular}
}
\label{tab:lk_comp}
\end{table}

\section{Evaluation}
\label{sec:eval}
\begin{table*}[t]
\caption{Energy-per-pixel-per-frame and end-to-end latency comparison between Navion~\cite{navion}, RoboVisio~\cite{robovisio}, and the proposed SEAL for keypoint detection (KD) and tracking (KT). Both original results and results scaled to a 28~nm process node are included for a fair comparison. Total values include digital pixel sensor (DPS) costs (Table~\ref{tab:frontend_e_l}).}
\begin{tabular}{|l|clccr|ccr|clr|}
\hline
\textbf{Metrics} & 
\multicolumn{5}{c|}{\textbf{Navion}} & 
\multicolumn{3}{c|}{\textbf{RoboVisio}} & 
\multicolumn{3}{c|}{\cellcolor[HTML]{EFEFEF}\textbf{\textsc{SEAL}}} \\ \cline{2-12} 
\multirow{2}{*}{} &
  \multicolumn{3}{c|}{\begin{tabular}[c]{@{}c@{}}KD+KT\\ (65 nm)\end{tabular}} &
  \multicolumn{1}{c|}{\begin{tabular}[c]{@{}c@{}}KD+KT\\ (28 nm)\end{tabular}} &
  \begin{tabular}[c]{@{}c@{}}\textbf{Total}\\ (28 nm)\end{tabular} &
  \multicolumn{1}{c|}{\begin{tabular}[c]{@{}c@{}}KD+KT\\ (22 nm)\end{tabular}} &
  \multicolumn{1}{c|}{\begin{tabular}[c]{@{}c@{}}KD+KT\\ (28 nm)\end{tabular}} &
  \begin{tabular}[c]{@{}c@{}}\textbf{Total}\\ (28 nm)\end{tabular} &
  \multicolumn{1}{c|}{\begin{tabular}[c]{@{}c@{}}KD+KT\\ (22 nm)\end{tabular}} &
  \multicolumn{1}{l|}{\begin{tabular}[c]{@{}l@{}}KD+KT\\ (28 nm)\end{tabular}} &
  \begin{tabular}[c]{@{}c@{}}\textbf{Total}\\ (28 nm)\end{tabular} \\ \hline
\multicolumn{1}{|l|}{\begin{tabular}[c]{@{}l@{}}\textbf{Energy} ($pJ$)\end{tabular}} &
  \multicolumn{3}{r|}{106.0} &
  \multicolumn{1}{r|}{18.2} &
  \textbf{150.2} &
  \multicolumn{1}{r|}{440.0} &
  \multicolumn{1}{r|}{543.5} &
  \textbf{675.5} &
  \multicolumn{1}{r|}{9.7} &
  \multicolumn{1}{r|}{12.0} &
  \textbf{18.9} \\ \hline
\multicolumn{1}{|l|}{\begin{tabular}[c]{@{}l@{}}\textbf{Latency} ($ms$)\end{tabular}} &
  \multicolumn{3}{r|}{14.1} &
  \multicolumn{1}{r|}{9.4} &
  \textbf{10.1} &
  \multicolumn{1}{r|}{23.4} &
  \multicolumn{1}{r|}{25.3} &
  \textbf{26.0} &
  \multicolumn{1}{r|}{0.7} &
  \multicolumn{1}{r|}{0.8} &
  \textbf{0.8} \\ \hline
\end{tabular}
\label{tab:comp_SoA}
\end{table*}

\subsection{Methodology}

\subsubsection{Analog design} 
\label{sec:eval:analog}The proposed ATC implementation (Sec.~\ref{sec:ATC}), the only \textsc{SEAL} component requiring customization at the analog level, was developed in Cadence Virtuoso and simulated with Cadence Spectre X in the TSMC 28~nm process. We analyze this design both in terms of energy consumption and latency, but not area. Obtaining the ATC area would require a layout under specific pixel size and sensor requirements, which is beyond the scope of this paper. Additionally, we do not introduce any extra analog components to the standard CMOS image sensor ATC.

\subsubsection{Digital design} The temporal (Sec.~\ref{sec:temp}) and frontend (Sec.~\ref{sec:quant}) processors were synthesized in the TSMC 22~nm process using Synopsys Design Compiler and verified through VCS cycle-accurate simulation and FPGA prototyping (Intel/Altera 10 GX development kit). Energy consumption was estimated using Synopsys PrimeTime PX with fully annotated switching activity data. All results were scaled to 28~nm using DeepScaleTool~\cite{deepscaletool} to match the ATC process. For the MIPI interface, an energy model~\cite{sensor-computing-arvr-frontier}, commonly used in recent in-sensor computing literature~\cite{blisscam, leca, camj}, was employed.

\subsubsection{Full system}\label{sec:eval-full-sys}  
To perform a system-level analysis of the entire VIO pipeline (Fig.~\ref{fig:draft_typical_VIO_pipeline}), the non-\textsc{SEAL} tasks were executed on three host platforms with varying performance capabilities and energy requirements: a Raspberry Pi 4 (RPi4) with an ARM Cortex-A72 CPU, a mobile Intel Core i7-8750H CPU, and an AMD Ryzen Threadripper PRO 5955WX CPU. The choice of RPi4 aligns with related studies~\cite{slimslam, hybvio} targeting VIO applications, while the more powerful CPUs provide a broader perspective, particularly for backend computations such as non-linear optimization in pose estimation.

The frameworks used for this evaluation are HybVIO~\cite{hybvio} and VINS-Mono~\cite{vins-mono} under monocular VIO settings. All components of the algorithms, excluding \textsc{SEAL}, were left unchanged, and the edge threshold for \textsc{SEAL}'s edge extraction (Sec.~\ref{sec:temp}) was kept constant. HybVIO employs a backend based on the Multi-State Constraint Kalman Filter, while VINS-Mono uses a backend based on non-linear optimization, demonstrating \textsc{SEAL}'s broad compatibility.

\subsubsection{Benchmark datasets.}
\label{sec:datasets} 
Localization accuracy was evaluated using the root mean square absolute trajectory error (RMS ATE) on the EuRoC~\cite{euroc_mav} dataset. EuRoC~\cite{euroc_mav} consists of 11 distinct sequences collected from a micro aerial vehicle's onboard sensors during multiple flights in two indoor environments. The sequences differ in lighting conditions, flight speeds, and overall difficulty. The most challenging cases (e.g., MH\_05) exhibit high-speed dynamics, motion blur, and poor illumination, all of which contribute to significant variations in accuracy across sequences. All sequences were recorded using global shutter cameras at a fixed frame rate of 20~fps, with a resolution of $752 \times 480$ pixels.

For high-frame-rate evaluation, we utilize the HD1K optical flow benchmark~\cite{hd1k}, a dataset comprising 36 autonomous driving sequences recorded at 200~fps with a resolution of $\text{2,560} \times \text{1,080}$ pixels.\footnote{High-fps VIO datasets exist~\cite{advio, uzh-fpv}, but they are not well-established. Thus, they do not form a good basis for comparison in this work. Their main objective is to challenge the current software frameworks~\cite{ram2021rp}.} We assess SEAL's keypoint detection and tracking performance, which directly impacts localization accuracy, as a proxy for localization accuracy at high frame rates.
The key accuracy metric in this context is the average End-Point Error (EPE). To compute EPE for each sequence, we consider all consecutive frame pairs~($f_i, f_{i+1}$). For each pair, keypoints are detected in $f_i$ and tracked to $f_{i+1}$. Keypoints that fall on pixel locations with invalid ground truth or uncertainties reported by the dataset are discarded. For the remaining keypoints, the Euclidean distance of their displacement from $f_i$ to $f_{i+1}$ is measured.
 
\subsection{Implementation Results}
\subsubsection{Area}
Replacing ADCs with ATCs saves resources by eliminating the TDC component (global counter and latches). This modification reduces the per-pixel SRAM area from $16.5~\mu\text{m}^2$~(obtained from the layout of an SRAM cell in 65~nm process and scaled to 28~nm using DeepScaleTool) to $1.65~\mu\text{m}^2$, assuming linear scaling with bit count (going from 10 bits per pixel to 1). \textsc{SEAL} utilizes this freed area for embedded processing functions. Post-synthesis results of our temporal processor show that it occupies $14.6~\mu\text{m}^2$ of area per pixel, which, when combined with the per-pixel SRAM, totals $16.3~\mu\text{m}^2$. As discussed in Sec.~\ref{sec:temp}, this would not have been possible with a Boolean implementation, which demands orders of magnitude more hardware resources for equivalent functionality. Since SEAL's temporal processor and SRAM together require less area than a conventional 10-bit per-pixel SRAM, this integration remains within the per-pixel area budget, ensuring feasibility within a modern pixel area.

The SEAL frontend processor occupies $0.33~\text{mm}^2$, an area comparable to recent approaches such as BlissCam~\cite{blisscam}, which uses $0.5~\text{mm}^2$ in a 22~nm process. In context, this represents a small fraction of the total pixel array area—$9.0~\text{mm}^2$ for a $752 \times 480$ resolution with a $5~\mu\text{m}$ pixel pitch—consistent with recent work on DPS~\cite{meta-stacked-sensor, dps-245erms, blisscam, cis-gs-480fps, stack4um-dps, dps-iisw21, dps-vlsi-21}.

\begin{table}[t]
\caption{Energy-per-pixel-per-frame and latency comparison between a baseline DPS, without processing capabilities, and our proposed DPS with \text{SEAL}.}
\begin{tabular}{|c|c|r|r|}
\hline
\textbf{Impl.} & \textbf{Component} & \multicolumn{1}{c|}{\textbf{Energy} ($pJ$)} & \multicolumn{1}{c|}{\textbf{Latency} ($ms$)} \\ \hline
 & ADC+Readout  & 32.0   & 0.1   \\ \cline{2-4} 
 & MIPI         & 100.0  & 0.6   \\ \cline{2-4} 
\multirow{-3}{*}{\begin{tabular}[c]{@{}c@{}}Base\\ DPS\end{tabular}}  & \textbf{Total}  & \textbf{132.0}  & \textbf{0.7}   \\ \hline
\cellcolor[HTML]{EFEFEF} & ATC       & 6.8   & 0.0001   \\ \cline{2-4} 
\cellcolor[HTML]{EFEFEF} & Temporal  & 0.02  & -        \\ \cline{2-4} 
\cellcolor[HTML]{EFEFEF} & Frontend  & 12.0  & 0.8      \\ \cline{2-4} 
\cellcolor[HTML]{EFEFEF} & MIPI      & 0.08  & 0.0009   \\ \cline{2-4} 
\multirow{-5}{*}{\cellcolor[HTML]{EFEFEF}\textbf{\begin{tabular}[c]{@{}c@{}}SEAL\\ DPS\end{tabular}}} & \textbf{Total} & \textbf{18.9} & \textbf{0.8}  \\ \hline
\end{tabular}
\label{tab:frontend_e_l}
\end{table}

\begin{table}[b]
    \centering
    \caption{Comparison of in-sensor processors based on target functionality and energy consumption. \textsc{SEAL} specializes in keypoint detection (KD) and keypoint tracking (KT).}
    \resizebox{\columnwidth}{!}{%
    \begin{tabular}{|l|c|c|c|c|}
    \hline
    \textbf{Work} & \textbf{Domain} & \textbf{Energy} & \textbf{Node} & \textbf{Function} \\ 
     &  & $(pJ/pix)$ & $(nm)$ & \\ 
    \hline
    LeCA \cite{leca} & Analog & 36.4  & 65 & Compression \\ \hline
    HOGEye \cite{hogeye}  & Analog & 24.3 & 130 & Feat. Extr. \\ \hline
    JSSC'18 \cite{jssc18-face-recog} & Mixed & 320 & 65 & Face Recog. \\ \hline
    JSEN'19 \cite{ieeesensors19-opt-flow} & Mixed & 243.3 & 180 & Dense Opt. Flow \\ \hline
    ISSCC'17 \cite{cis-140gops} & Digital & 287 & 90/60 & Image Proc.  \\ \hline
    \rowcolor[HTML]{EFEFEF}
    \textsc{\textbf{SEAL}} & Digital & 18.9 & 28 & KD+KT \\ \hline
    \end{tabular}
    }
    \label{tab:comp_cis}
\end{table}

\subsubsection{Energy consumption} 

Table~\ref{tab:comp_SoA} presents a comparative analysis of \textsc{SEAL} against recent works on keypoint detection and tracking acceleration. The reported total energy consumption figures include DPS-related costs, as detailed in Table~\ref{tab:frontend_e_l}. \textsc{SEAL} achieves $7.9\times$ and $35.7\times$ energy savings compared to Navion~\cite{navion} and RoboVisio~\cite{robovisio}, respectively. When considering only processing energy, excluding DPS costs, \textsc{SEAL} offers $1.5\times$ and $45.3\times$ savings. For reference, Navion consumes an estimated 18.2~pJ for keypoint detection and tracking, while ADC, SRAM readout, and MIPI communication contribute an additional 132~pJ.

Although Navion and RoboVisio represent the state of the art in keypoint detection and tracking acceleration, both operate as off-sensor solutions. To the best of our knowledge, no existing in-sensor approach targets the same functionality as \textsc{SEAL}. As a result, Table~\ref{tab:comp_cis} emphasizes differences in both target functionality and energy consumption, measured in pJ/pixel.

\begin{figure}[t]
    \centering
    \includegraphics[width=0.88\linewidth]{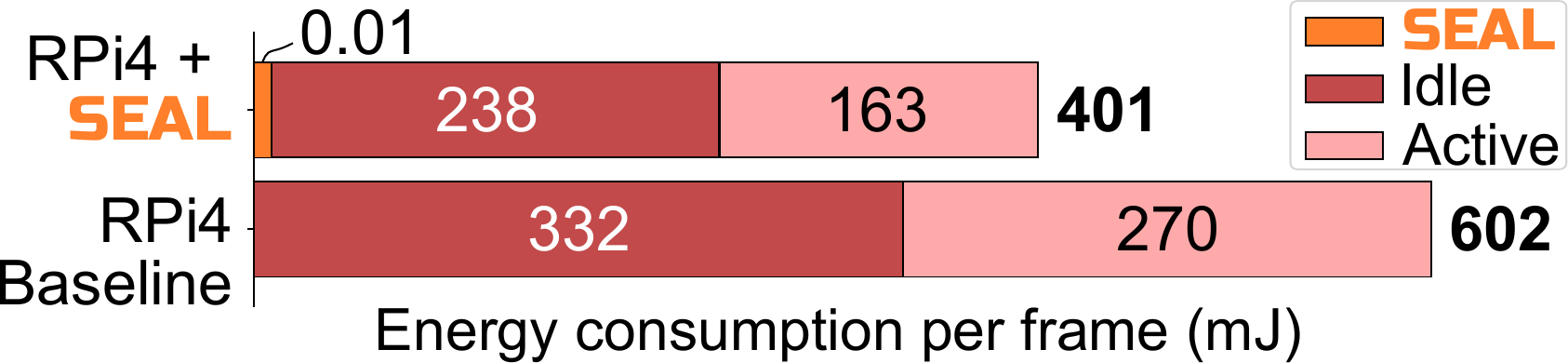}
    \caption{Energy-per-frame comparison ($mJ$) for HybVIO on RPi4, with and without \textsc{SEAL}. A breakdown of energy consumption is provided, including the energy consumed by \textsc{SEAL}, the energy consumed by the RPi4 for executing the (remaining) HybVIO tasks (denoted as active), and the energy consumed by the RPi4 when it is idle (denoted as idle). Energy consumption on the RPi4 was measured using an external power meter.}
    \Description{Bar chart comparing energy consumption per frame on RPi4 with and without SEAL, showing SEAL significantly reduces total energy by lowering both idle and active power components.}
    \label{fig:rpi_power_breakdown}
\end{figure}

Lastly, Fig.~\ref{fig:rpi_power_breakdown} shows the energy consumption analysis of the complete localization system, including RANSAC and backend optimizations. We use an RPi4 running HybVIO as our baseline configuration. This setup requires transmitting all raw data to the RPi4 for processing. In contrast, \textsc{SEAL} performs keypoint detection and tracking inside the sensor, reducing data volume by over 99\%. This yields a $1.5\times$ decrease in total system energy consumption. The analysis accounts for both active and idle energy consumption of the host RPi4, with idle energy---consumed when the RPi4 is not actively processing workloads---comprising over 55\% of its energy consumption. 

\subsubsection{Latency}
\label{sec:latency}
Table~\ref{tab:comp_SoA} presents an end-to-end latency comparison between Navion, RoboVisio, and \textsc{SEAL}. Starting from the moment the image is captured by the pixel array, \textsc{SEAL} completes keypoint detection and tracking (KD and KT) for a frame in 0.8~ms at frame rates up to 1,250~fps---a detailed timing breakdown is available in Table~\ref{tab:frontend_e_l}. In contrast, Navion requires 10.1~ms (13$\times$ longer) and RoboVisio takes 26.0~ms (33$\times$ longer) from sensing to tracking. The primary source of latency in Navion and RoboVisio is the processing stage---unlike energy consumption, which is dominated by the base DPS. For example, in Navion, sensing and MIPI communication take 0.7~ms, whereas keypoint detection and tracking require 9.4~ms.

\begin{table}[t]

\caption{End-to-end latency ($ms$) and system frame rate ($fps$) comparison for HybVIO on three platforms: Raspberry Pi 4 (RPi4), an Intel Core i7 CPU, and an AMD Threadripper CPU, both with and without \textsc{SEAL}. The results were obtained from HybVIO's internal timers, isolating the latency contributions of individual algorithmic components: keypoint detection (KD), keypoint tracking (KT), RANSAC, and the backend (BE). The experiments on host devices were performed on a single core. For configurations including \text{SEAL}, the latency costs of KD and KT are integrated into the DPS component. In frame rate calculations, DPS latency is excluded, as it is masked by the off-sensor processing bottleneck.}

\centering
\begin{tabular}{|l|rr|rr|rr|}
\hline
\textbf{Device} & \multicolumn{2}{c|}{RPi4} & \multicolumn{2}{c|}{\begin{tabular}[c]{@{}c@{}} i7\end{tabular}} & \multicolumn{2}{c|}{\begin{tabular}[c]{@{}c@{}}Threadripper\end{tabular}} \\ \hline
\textbf{Config.} & \multicolumn{1}{c|}{Base} & \cellcolor[HTML]{EFEFEF}\textbf{SEAL} & \multicolumn{1}{c|}{Base} & \cellcolor[HTML]{EFEFEF}\textbf{SEAL} & \multicolumn{1}{c|}{Base} & \cellcolor[HTML]{EFEFEF}\textbf{SEAL} \\ \hline
DPS & \multicolumn{1}{r|}{0.7} & 0.8 & \multicolumn{1}{r|}{0.7} & 0.8 & \multicolumn{1}{r|}{0.7} & 0.8 \\ \hline
KD & \multicolumn{1}{r|}{25.4} & - & \multicolumn{1}{r|}{6.2} & - & \multicolumn{1}{r|}{5.4} & - \\ \hline
KT & \multicolumn{1}{r|}{23.6} & - & \multicolumn{1}{r|}{8.6} & - & \multicolumn{1}{r|}{7.6} & - \\ \hline
RANSAC & \multicolumn{1}{r|}{5.6} & 5.6 & \multicolumn{1}{r|}{2.9} & 2.9 & \multicolumn{1}{r|}{2.4} & 2.4 \\ \hline
BE & \multicolumn{1}{r|}{93.6} & 93.6 & \multicolumn{1}{r|}{8.6} & 8.6 & \multicolumn{1}{r|}{6.8} & 6.8 \\ \hline
\textbf{Total lat.} & \multicolumn{1}{r|}{\textbf{148.9}} & \textbf{100.0} & \multicolumn{1}{r|}{\textbf{27.0}} & \textbf{12.3} & \multicolumn{1}{r|}{\textbf{22.9}} & \textbf{10.0} \\ \hline

\textbf{Frame rate} & \multicolumn{1}{r|}{\textbf{6.7}} & \textbf{10.1} & \multicolumn{1}{r|}{\textbf{38.0}} & \textbf{87.0} & \multicolumn{1}{r|}{\textbf{45.0}} & \textbf{108.7} \\ \hline

\end{tabular}
\label{tab:hybvio_latencies}
\end{table}

A breakdown of end-to-end per-frame localization latency across different platforms, all running the HybVIO framework, is provided in Table~\ref{tab:hybvio_latencies}. The distribution and absolute values of processing times vary significantly across host platforms. For instance, backend processing consumes 63\% of total processing time on the RPi4, but only 33\% on the i7 processor. These variations impact \textsc{SEAL}'s relative performance improvements: we observe 1.5$\times$, 2.3$\times$, and 2.4$\times$ improvements in frame rate on the RPi4, i7, and Threadripper configurations, respectively. Notably, \textsc{SEAL} shifts the performance bottleneck on the i7 and Threadripper systems from keypoint detection and tracking (the targets of \textsc{SEAL}) to backend processing, suggesting opportunities for further optimization in this area. 
 
\subsection{Accuracy Results}
\label{sec:eval-acc}

\subsubsection{EuRoC dataset, fixed edge threshold}
Table~\ref{tab:comp-acc} presents a comparative analysis of localization accuracy for HybVIO and VINS-Mono on EuRoC. The baseline case assumes full execution on the host processor, independent of the processor choice. Integrating \textsc{SEAL} with HybVIO reduces the average error by 1.0~cm, whereas its integration with VINS-Mono increases the average error by 0.3~cm.

A detailed sequence-level analysis reveals no consistent trend: the impact of \textsc{SEAL} on accuracy varies across frameworks and sequences, ranging from a 10~cm error reduction (e.g., on the MH\_05 sequence with HybVIO) to a 4~cm error increase (e.g., on MH\_01 with HybVIO and V1\_01 with VINS-Mono). These accuracy variations could potentially be mitigated through parameter tuning. Both HybVIO and VINS-Mono expose numerous configurable parameters (e.g., number of keypoints, optimization iterations, outlier rejection thresholds), each of which can influence accuracy in non-uniform ways. Consequently, it is standard practice to statically optimize these parameters for different sensor resolutions, frame rates, and deployment conditions~\cite{slimslam}. However, such tuning lies outside the scope of this work. In our experiments, no changes were made to the algorithms or the HybVIO and VINS-Mono frameworks beyond integrating the \textsc{SEAL} frontend. The backend parameters used during evaluation were identical to those in the original implementations~\cite{hybvio, vins-mono}. The parameters for \textsc{SEAL} were aligned with the frontend configuration of HybVIO.

\subsubsection{EuRoC dataset, flexible edge threshold} While implementing flexible thresholding in hardware is beyond the scope of this work, we evaluate its potential to improve accuracy. Table~\ref{tab:edge-threshold} presents results for edge threshold values ranging from 17 to 30 units. In general, higher thresholds produce sparser edge maps with fewer detected edges, while lower thresholds yield denser maps. Since the number of true edges in a scene varies across frames and sequences, dynamically adjusting the edge threshold based on scene content---similar to an auto-exposure mechanism---achieves an average accuracy improvement of 16.4\% compared to a fixed-threshold \textsc{SEAL} configuration integrated with HybVIO.

\begin{table}[t]
\caption{Localization accuracy comparison (RMS ATE in $cm$) between baseline and \textsc{SEAL} configurations on HybVIO (with an edge threshold of $N=17$) and VINS-Mono (with an edge threshold of $N=13$) across the 11 EuRoC sequences. Lower values indicate higher accuracy.}
\begin{tabular}{|l|r|r|r|r|} 
\hline
\multirow{2}{*}{\textbf{Sequence}} & \multicolumn{2}{c|}{\textbf{HybVIO}} & \multicolumn{2}{c|}{\textbf{VINS-Mono}} \\ \cline{2-5}
& \textbf{Base} & \makebox[0pt][l]{\hspace{-0.6em}\rule[2ex]{8.5ex}{\arrayrulewidth}}\cellcolor[HTML]{EFEFEF}\textbf{SEAL}
 & \textbf{Base} & \makebox[0pt][l]{\hspace{-0.6em}\rule[2ex]{8.5ex}{\arrayrulewidth}}\cellcolor[HTML]{EFEFEF}\textbf{SEAL} \\ \hline  
MH\_01 & \multicolumn{1}{r|}{24}     & 28     & \multicolumn{1}{r|}{15}     & 17     \\ \hline
MH\_02 & \multicolumn{1}{r|}{14}     & 16     & \multicolumn{1}{r|}{15}     & 16     \\ \hline
MH\_03 & \multicolumn{1}{r|}{33}     & 28     & \multicolumn{1}{r|}{22}     & 20     \\ \hline
MH\_04 & \multicolumn{1}{r|}{26}     & 27     & \multicolumn{1}{r|}{32}     & 34     \\ \hline
MH\_05 & \multicolumn{1}{r|}{39}     & 29     & \multicolumn{1}{r|}{30}     & 32     \\ \hline
V1\_01 & \multicolumn{1}{r|}{6}      & 6      & \multicolumn{1}{r|}{8}      & 12     \\ \hline
V1\_02 & \multicolumn{1}{r|}{7}      & 7      & \multicolumn{1}{r|}{11}     & 9     \\ \hline
V1\_03 & \multicolumn{1}{r|}{11}     & 11     & \multicolumn{1}{r|}{18}     & 18     \\ \hline
V2\_01 & \multicolumn{1}{r|}{5}      & 6      & \multicolumn{1}{r|}{8}      & 10      \\ \hline
V2\_02 & \multicolumn{1}{r|}{15}     & 10      & \multicolumn{1}{r|}{16}     & 12     \\ \hline
V2\_03 & \multicolumn{1}{r|}{13}     & 14     & \multicolumn{1}{r|}{27}     & 26     \\ \hline
\textbf{Mean} &
  \multicolumn{1}{r|}{\textbf{17.5}} &
  \textbf{16.5} &
  \multicolumn{1}{r|}{\textbf{18.4}} &
  \textbf{18.7} \\ \hline
\textbf{Std dev} &
  \multicolumn{1}{r|}{\textbf{11.4}} &
  \textbf{9.1} &
  \multicolumn{1}{r|}{\textbf{8.4}} &
  \textbf{8.2} \\ \hline
\end{tabular}
\label{tab:comp-acc}
\end{table}

\begin{table}[t]
\caption{Accuracy comparison (RMS ATE in $cm$) of \textsc{SEAL} configurations integrated with HybVIO on the EuRoC dataset, evaluated across edge thresholds $N \in [17, 30]$. The best accuracy for each sequence is highlighted in bold.}

\begin{tabular}{|l|r|r|r|r|r|r|r|} 
\hline
\multirow{2}{*}{\textbf{Sequence}} & \multicolumn{6}{c|}{\textbf{Edge Threshold Value, $N$}} & \multirow{2}{*}{\textbf{Best}}  \\ 
\cline{2-7}
 & \multicolumn{1}{c|}{\textbf{17}} & \multicolumn{1}{c|}{\textbf{18}} & \multicolumn{1}{c|}{\textbf{21}} & \multicolumn{1}{c|}{\textbf{22}} & \multicolumn{1}{c|}{\textbf{24}} & \multicolumn{1}{c|}{\textbf{30}} & \\ 
\hline

MH\_01 & \multicolumn{1}{r|}{28} & \multicolumn{1}{r|}{20} & \multicolumn{1}{r|}{28}   & \multicolumn{1}{r|}{24} & \multicolumn{1}{r|}{\textbf{18}} & \multicolumn{1}{r|}{20} & 18 \\ \hline
MH\_02 & \multicolumn{1}{r|}{16} & \multicolumn{1}{r|}{12} & \multicolumn{1}{r|}{\textbf{11}} & \multicolumn{1}{r|}{12} & \multicolumn{1}{r|}{14} & \multicolumn{1}{r|}{14} & 11 \\ \hline
MH\_03 & \multicolumn{1}{r|}{28} & \multicolumn{1}{r|}{26} & \multicolumn{1}{r|}{25} & \multicolumn{1}{r|}{\textbf{20}} & \multicolumn{1}{r|}{28} & \multicolumn{1}{r|}{33} & 20 \\ \hline
MH\_04 & \multicolumn{1}{r|}{\textbf{27}} & \multicolumn{1}{r|}{\textbf{27}} & \multicolumn{1}{r|}{32}  & \multicolumn{1}{r|}{\textbf{27}} & \multicolumn{1}{r|}{31} & \multicolumn{1}{r|}{40} & 27 \\ \hline
MH\_05 & \multicolumn{1}{r|}{\textbf{29}} & \multicolumn{1}{r|}{35} & \multicolumn{1}{r|}{34}  & \multicolumn{1}{r|}{30} & \multicolumn{1}{r|}{51} & \multicolumn{1}{r|}{49} & 29 \\ \hline
V1\_01 & \multicolumn{1}{r|}{6}  & \multicolumn{1}{r|}{\textbf{5}}  & \multicolumn{1}{r|}{7}   & \multicolumn{1}{r|}{6}  & \multicolumn{1}{r|}{7} & \multicolumn{1}{r|}{9} & 5 \\ \hline
V1\_02 & \multicolumn{1}{r|}{\textbf{7}}  & \multicolumn{1}{r|}{\textbf{7}}  & \multicolumn{1}{r|}{\textbf{7}}   & \multicolumn{1}{r|}{10} & \multicolumn{1}{r|}{9} & \multicolumn{1}{r|}{11} & 7 \\ \hline
V1\_03 & \multicolumn{1}{r|}{11} & \multicolumn{1}{r|}{12} & \multicolumn{1}{r|}{12}   & \multicolumn{1}{r|}{\textbf{9}} & \multicolumn{1}{r|}{11} & \multicolumn{1}{r|}{13} & 9 \\ \hline
V2\_01 & \multicolumn{1}{r|}{6}  & \multicolumn{1}{r|}{7}  & \multicolumn{1}{r|}{7}   & \multicolumn{1}{r|}{6}  & \multicolumn{1}{r|}{8} & \multicolumn{1}{r|}{\textbf{5}} & 5 \\ \hline
V2\_02 & \multicolumn{1}{r|}{10} & \multicolumn{1}{r|}{\textbf{7}}  & \multicolumn{1}{r|}{10}  & \multicolumn{1}{r|}{13} & \multicolumn{1}{r|}{13} & \multicolumn{1}{r|}{17} & 7 \\ \hline
V2\_03 & \multicolumn{1}{r|}{\textbf{14}} & \multicolumn{1}{r|}{\textbf{14}} & \multicolumn{1}{r|}{17}   & \multicolumn{1}{r|}{17} & \multicolumn{1}{r|}{15} & \multicolumn{1}{r|}{23} & 14 \\ \hline
\textbf{Mean} &  \multicolumn{1}{r|}{\textbf{16.5}} & \multicolumn{1}{r|}{\textbf{15.6}} & \multicolumn{1}{r|}{\textbf{17.3}} & \multicolumn{1}{r|}{\textbf{15.8}} &  \multicolumn{1}{r|}{\textbf{18.6}} & \multicolumn{1}{r|}{\textbf{21.3}} & \textbf{13.8} \\ \hline
\textbf{Std dev} &  \multicolumn{1}{r|}{\textbf{9.1}} & \multicolumn{1}{r|}{\textbf{9.5}} & \multicolumn{1}{r|}{\textbf{10.0}} & \multicolumn{1}{r|}{\textbf{8.0}} &  \multicolumn{1}{r|}{\textbf{12.6}} & \multicolumn{1}{r|}{\textbf{13.2}} & \textbf{8.2} \\ \hline

\end{tabular}
\label{tab:edge-threshold}
\end{table}

\subsubsection{HD1K dataset}
Finally, we evaluate SEAL's high-speed tracking performance on HD1K~\cite{hd1k}, a high-frame-rate dataset, and compare it against a software baseline that uses GFTT and LK optical flow without algorithmic modifications. Table~\ref{tab:hd1k-opt-flow} summarizes the average EPEs of \textsc{SEAL} across 36 sequences relative to the baseline. In the vast majority of cases, \textsc{SEAL}’s performance closely matches that of the baseline. We highlight results for the five sequences where \textsc{SEAL} (with $N=25$) differs by more than $\pm$2 pixels. To provide context, we also report the mean and standard deviation of errors both across these five sequences and across all 36. Additionally, we include results assuming a flexible threshold $N$. Consistent with our EuRoC findings, this flexibility leads to accuracy improvements---51.1\% over \textsc{SEAL} with a fixed threshold and 31.3\% over the baseline.

\begin{table}[h]

\caption{Optical flow accuracy comparison (average EPE in pixels) between the baseline and \textsc{SEAL} configurations, using both fixed and flexible edge thresholds on HD1K. Only sequences with an average EPE difference greater than $\pm$2 pixels between the baseline and fixed-threshold \textsc{SEAL} are shown. The last two rows report the mean and standard deviation across all 36 HD1K sequences.}
\vspace{-2mm}
\begin{tabular}{|l|r|rlr|}
\hline
\multicolumn{1}{|c|}{} &  & \multicolumn{3}{c|}{\cellcolor[HTML]{EFEFEF}\textbf{SEAL}} \\ \cline{3-5} 
\multicolumn{1}{|c|}{} &  & \multicolumn{1}{c|}{\textbf{Fixed N}} & \multicolumn{2}{c|}{\textbf{Flexible}} \\
\multicolumn{1}{|c|}{\multirow{-3}{*}{\textbf{Sequence}}} & \multirow{-3}{*}{\textbf{Base}} & \multicolumn{1}{c|}{\textbf{(N = 25)}} & \multicolumn{2}{c|}{\textbf{(N $\in$ {[}20, 45{]})}} \\ \hline
6 & 4.12 & \multicolumn{1}{r|}{0.43} & \multicolumn{1}{r}{(N = 24)} & 0.15 \\ \hline
10 & 3.20 & \multicolumn{1}{r|}{13.01} & \multicolumn{1}{r}{(N = 33)} & 10.32 \\ \hline
19 & 3.00 & \multicolumn{1}{r|}{0.45} & \multicolumn{1}{r}{(N = 25)} & 0.45 \\ \hline
34 & 0.17 & \multicolumn{1}{r|}{2.57} & \multicolumn{1}{r}{(N = 40)} & 0.28 \\ \hline
35 & 1.24 & \multicolumn{1}{r|}{5.37} & \multicolumn{1}{r}{(N = 38)} & 0.43 \\ \hline
\textbf{Mean} & \textbf{2.35} & \multicolumn{1}{r|}{\textbf{4.37}} & \textbf{} & \textbf{2.33} \\ \hline
\textbf{Std dev} & \textbf{1.43} & \multicolumn{1}{r|}{\textbf{4.69}} & \textbf{} & \textbf{4.00} \\ \hline \hline
\textbf{Mean $\forall$ HD1K seq.} & \textbf{0.96} & \multicolumn{1}{r|}{\textbf{1.35}} & \textbf{} & \textbf{0.66} \\ \hline
\textbf{Std dev $\forall$ HD1K seq.} & \textbf{0.97} & \multicolumn{1}{r|}{\textbf{2.24}} & \textbf{} & \textbf{1.71} \\ \hline
\end{tabular}
\label{tab:hd1k-opt-flow}
\end{table}

\vspace{-2mm}
\section{Conclusion}
With modern applications increasingly dependent on on-device processing of sensor data for real-time perception and decision-making, the need for sensor-processor integration will only continue to grow. Existing approaches to in-sensor computing include both analog and digital methods, each presenting unique trade-offs. Our response to the analog-versus-digital dilemma is race logic---a temporal paradigm that processes delay-coded data, where delays are analogous to variable values, using entirely digital circuitry.

This paper highlights new frontiers for exploration at the intersection of temporal and in-sensor computing through \textsc{SEAL}, an architecture that performs keypoint detection and tracking directly within an image sensor, while consuming $7\times$ less energy than standard digital pixel sensors without processing capabilities. It also has $13\text{--}33\times$ lower latency than state-of-the-art off-sensor accelerators and reduces data volume sent to the host processor by >99\%. \textsc{SEAL} achieves this through a series of co-optimizations: (i) area- and energy-efficient ATCs replace ADCs, with their latency adjusted to shrink the temporal processor that follows; (ii) race logic's single-wire-per-variable and single-event-per-wire properties enable pixel-parallel denoising and edge extraction, which in turn facilitate vector-parallelism and aggressive quantizations in the frontend processor for minimal SRAM usage; and (iii) binarized edges and ternary filters simplify gradient calculations and allow their LUT-based hardware realization, maintaining $\pm$1~cm RMS ATE accuracy compared to software implementations.

Looking ahead, we foresee opportunities for \textsc{SEAL} across multiple levels. Circuit-level advancements could enable flexible edge thresholding for greater accuracy, while system-wide deployment in AR/VR and drone navigation could help meet stringent latency goals---e.g., <5~ms for AR/VR~\cite{illixr} and <30~ms for MAVs~\cite{stereo-processor-mav}. More broadly, our temporal processing approach could extend to other interfaces incorporating time-to-digital conversion, such as those in acoustic sensing, LiDAR, and single-photon detection systems.

\begin{acks}
The authors thank Armand Behroozi, Panagiotis Papanikolaou, Jennifer Volk, Krisztian Flautner, Hyunsoo Song, and the anonymous reviewers for their feedback. They also gratefully acknowledge Intel/Altera for the FPGA boards that facilitated this research.
\end{acks}

\bibliographystyle{ACM-Reference-Format}
\bibliography{refs}

@inproceedings{seal,
author = {Hou, Ryan and Twomey, Thomas and Milionis, Vasileios and Dikopoulos, Evangelos and Ma, Tianrui and Zhu, Yuhao and Tzimpragos, Georgios},
title = {SEAL: A Single-Event Architecture for In-Sensor Visual Localization},
year = {2025},
isbn = {9798400712616},
publisher = {Association for Computing Machinery},
address = {New York, NY, USA},
url = {https://doi.org/10.1145/3695053.3731034},
doi = {10.1145/3695053.3731034},
booktitle = {Proceedings of the 52nd Annual International Symposium on Computer Architecture},
pages = {1659–1674},
numpages = {16},
location = {
},
series = {ISCA '25}
}

@inproceedings{boosted_race_trees_2019,
author = {Tzimpragos, Georgios and Madhavan, Advait and Vasudevan, Dilip and Strukov, Dmitri and Sherwood, Timothy},
title = {Boosted Race Trees for Low Energy Classification},
year = {2019},
isbn = {9781450362405},
publisher = {Association for Computing Machinery},
address = {New York, NY, USA},
url = {https://doi.org/10.1145/3297858.3304036},
doi = {10.1145/3297858.3304036},
booktitle = {Proceedings of the Twenty-Fourth International Conference on Architectural Support for Programming Languages and Operating Systems},
pages = {215–228},
numpages = {14},
location = {Providence, RI, USA},
series = {ASPLOS '19}
}

@inproceedings{temporal-conv,
author = {Gretsch, Rhys and Song, Peiyang and Madhavan, Advait and Lau, Jeremy and Sherwood, Timothy},
title = {Energy Efficient Convolutions with Temporal Arithmetic},
year = {2024},
isbn = {9798400703850},
publisher = {Association for Computing Machinery},
address = {New York, NY, USA},
url = {https://doi.org/10.1145/3620665.3640395},
doi = {10.1145/3620665.3640395},
booktitle = {Proceedings of the 29th ACM International Conference on Architectural Support for Programming Languages and Operating Systems, Volume 2},
pages = {354–368},
numpages = {15},
location = {La Jolla, CA, USA},
series = {ASPLOS '24}
}

@inproceedings{sfq-temporal,
author = {Tzimpragos, Georgios and Vasudevan, Dilip and Tsiskaridze, Nestan and Michelogiannakis, George and Madhavan, Advait and Volk, Jennifer and Shalf, John and Sherwood, Timothy},
title = {A Computational Temporal Logic for Superconducting Accelerators},
year = {2020},
isbn = {9781450371025},
publisher = {Association for Computing Machinery},
address = {New York, NY, USA},
url = {https://doi.org/10.1145/3373376.3378517},
doi = {10.1145/3373376.3378517},
booktitle = {Proceedings of the Twenty-Fifth International Conference on Architectural Support for Programming Languages and Operating Systems},
pages = {435–448},
numpages = {14},
location = {Lausanne, Switzerland},
series = {ASPLOS '20}
}

@inproceedings{race-logic-isca14,
author = {Madhavan, Advait and Sherwood, Timothy and Strukov, Dmitri},
title = {Race logic: a hardware acceleration for dynamic programming algorithms},
year = {2014},
isbn = {9781479943944},
publisher = {IEEE Press},
booktitle = {Proceeding of the 41st Annual International Symposium on Computer Architecuture},
pages = {517–528},
numpages = {12},
location = {Minneapolis, Minnesota, USA},
series = {ISCA '14}
}

@misc{adcs-4-cis,
  title = {ADCs for CMOS Image Sensors (an overview)},
  author = {Levski, Deyan},
  note  =  {\url{https://transistorized.net/litmat/ouadcs/OU-ADCs-short.pdf}},
}

@INPROCEEDINGS{blisscam,
  author={Feng, Yu and Ma, Tianrui and Zhu, Yuhao and Zhang, Xuan},
  booktitle={2024 ACM/IEEE 51st Annual International Symposium on Computer Architecture (ISCA)}, 
  title={BlissCam: Boosting Eye Tracking Efficiency with Learned In-Sensor Sparse Sampling}, 
  year={2024},
  volume={},
  number={},
  pages={1262-1277},
  doi={10.1109/ISCA59077.2024.00094}}

@inproceedings{camJ,
author = {Ma, Tianrui and Feng, Yu and Zhang, Xuan and Zhu, Yuhao},
title = {CAMJ: Enabling System-Level Energy Modeling and Architectural Exploration for In-Sensor Visual Computing},
year = {2023},
isbn = {9798400700958},
publisher = {Association for Computing Machinery},
address = {New York, NY, USA},
url = {https://doi.org/10.1145/3579371.3589064},
doi = {10.1145/3579371.3589064},
booktitle = {Proceedings of the 50th Annual International Symposium on Computer Architecture},
articleno = {29},
numpages = {14},
location = {Orlando, FL, USA},
series = {ISCA '23}
}

@article{in-sensor-arvr-power,
author = {Sun, Xiaoyu and Peng, Xiaochen and Zhang, Sai Qian and Gomez, Jorge and Khwa, Win-San and Sarwar, Syed Shakib and Li, Ziyun and Cao, Weidong and Wang, Zhao and Liu, Chiao and Chang, Meng-Fan and De Salvo, Barbara and Akarvardar, Kerem and Wong, H.-S. Philip},
title = {Estimating Power, Performance, and Area for On-Sensor Deployment of AR/VR Workloads Using an Analytical Framework},
year = {2024},
issue_date = {November 2024},
publisher = {Association for Computing Machinery},
address = {New York, NY, USA},
volume = {29},
number = {6},
issn = {1084-4309},
url = {https://doi.org/10.1145/3670404},
doi = {10.1145/3670404},
journal = {ACM Trans. Des. Autom. Electron. Syst.},
month = sep,
articleno = {93},
numpages = {27}
}

@INPROCEEDINGS{sensor-computing-arvr-frontier,
  author={Liu, Chiao and Chen, Song and Tsai, Tsung-Hsun and de Salvo, Barbara and Gomez, Jorge},
  booktitle={2022 IEEE International Solid-State Circuits Conference (ISSCC)}, 
  title={Augmented Reality - The Next Frontier of Image Sensors and Compute Systems}, 
  year={2022},
  volume={65},
  number={},
  pages={426-428},
  doi={10.1109/ISSCC42614.2022.9731584}}

@INPROCEEDINGS{meta-stacked-sensor-iedm,
  author={Liu, Chiao and Bainbridge, Lyle and Berkovich, Andrew and Chen, Song and Gao, Wei and Tsai, Tsung-Hsun and Mori, Kazuya and Ikeno, Rimon and Uno, Masayuki and Isozaki, Toshiyuki and Tsai, Yu-Lin and Takayanagi, Isao and Nakamura, Junichi},
  booktitle={2020 IEEE International Electron Devices Meeting (IEDM)}, 
  title={A 4.6$\mu$m, 512×512, Ultra-Low Power Stacked Digital Pixel Sensor with Triple Quantization and 127dB Dynamic Range}, 
  year={2020},
  volume={},
  number={},
  pages={16.1.1-16.1.4},
  doi={10.1109/IEDM13553.2020.9371913}}

@ARTICLE{meta-stacked-sensor,
  author={Ikeno, Rimon and Mori, Kazuya and Uno, Masayuki and Miyauchi, Ken and Isozaki, Toshiyuki and Takayanagi, Isao and Nakamura, Junichi and Wuu, Shou-Gwo and Bainbridge, Lyle and Berkovich, Andrew and Chen, Song and Chilukuri, Ramakrishna and Gao, Wei and Tsai, Tsung-Hsun and Liu, Chiao},
  journal={IEEE Transactions on Electron Devices}, 
  title={A 4.6-$\mu$m, 127-dB Dynamic Range, Ultra-Low Power Stacked Digital Pixel Sensor With Overlapped Triple Quantization}, 
  year={2022},
  volume={69},
  number={6},
  pages={2943-2950},
  doi={10.1109/TED.2021.3121352}}

@ARTICLE{dps-245erms,
  author={Seo, Min-Woong and Chu, Myunglae and Jung, Hyun-Yong and Kim, Suksan and Song, Jiyoun and Bae, Daehee and Lee, Sanggwon and Lee, Junan and Kim, Sung-Yong and Lee, Jongyeon and Kim, Minkyung and Lee, Gwi-Deok and Shim, Heesung and Um, Changyong and Kim, Changhwa and Baek, In-Gyu and Kwon, Doowon and Kim, Hongki and Choi, Hyuksoon and Go, Jonghyun and Ahn, Jungchak and Lee, Jae-Kyu and Moon, Chang-Rok and Lee, Kyupil and Kim, Hyoung-Sub},
  journal={IEEE Journal of Solid-State Circuits}, 
  title={2.45 e-RMS Low-Random-Noise, 598.5 mW Low-Power, and 1.2 kfps High-Speed 2-Mp Global Shutter CMOS Image Sensor With Pixel-Level ADC and Memory}, 
  year={2022},
  volume={57},
  number={4},
  pages={1125-1137},
  doi={10.1109/JSSC.2022.3142436}}

@ARTICLE{dps-69um,
  author={Sakakibara, Masaki and Ogawa, Koji and Sakai, Shin and Tochigi, Yasuhisa and Honda, Katsumi and Kikuchi, Hidekazu and Wada, Takuya and Kamikubo, Yasunobu and Miura, Tsukasa and Nakamizo, Masahiko and Jyo, Naoki and Hayashibara, Ryo and Miyata, Shinya and Yamamoto, Satoshi and Ota, Yoshiyuki and Takahashi, Hirotsugu and Taura, Tadayuki and Oike, Yusuke and Tatani, Keiji and Ezaki, Takayuki and Hirayama, Teruo},
  journal={IEEE Journal of Solid-State Circuits}, 
  title={A 6.9- $\mu$ m Pixel-Pitch Back-Illuminated Global Shutter CMOS Image Sensor With Pixel-Parallel 14-Bit Subthreshold ADC}, 
  year={2018},
  volume={53},
  number={11},
  pages={3017-3025},
  doi={10.1109/JSSC.2018.2863947}}

@ARTICLE{stack4um-dps,
  author={Mori, Kazuya and Yasuda, Naoto and Miyauchi, Ken and Isozaki, Toshiyuki and Takayanagi, Isao and Nakamura, Junichi and Chien, Ho-Ching and Fu, Ken and Wuu, Shou-Gwo and Berkovich, Andrew and Chen, Song and Gao, Wei and Liu, Chiao},
  journal={IEEE Transactions on Electron Devices}, 
  title={A 4.0 $\mu$m Stacked Digital Pixel Sensor Operating in a Dual Quantization Mode for High Dynamic Range}, 
  year={2022},
  volume={69},
  number={6},
  pages={2957-2964},
  doi={10.1109/TED.2022.3164032}}

@ARTICLE{3d-in-sensor-compr,
  author={Lie, Denny and Chae, Kwanyeob and Mukhopadhyay, Saibal},
  journal={IEEE Transactions on Components, Packaging and Manufacturing Technology}, 
  title={Analysis of the Performance, Power, and Noise Characteristics of a CMOS Image Sensor With 3-D Integrated Image Compression Unit}, 
  year={2014},
  volume={4},
  number={2},
  pages={198-208},
  doi={10.1109/TCPMT.2013.2295412}}

@ARTICLE{3d-cis-dnn,
  author={Amir, Mohammad Faisal and Ko, Jong Hwan and Na, Taesik and Kim, Duckhwan and Mukhopadhyay, Saibal},
  journal={IEEE Sensors Journal}, 
  title={3-D Stacked Image Sensor With Deep Neural Network Computation}, 
  year={2018},
  volume={18},
  number={10},
  pages={4187-4199},
  doi={10.1109/JSEN.2018.2817632}}

@ARTICLE{jssc18-face-recog,
  author={Bong, Kyeongryeol and Choi, Sungpill and Kim, Changhyeon and Han, Donghyeon and Yoo, Hoi-Jun},
  journal={IEEE Journal of Solid-State Circuits}, 
  title={A Low-Power Convolutional Neural Network Face Recognition Processor and a CIS Integrated With Always-on Face Detector}, 
  year={2018},
  volume={53},
  number={1},
  pages={115-123},
  doi={10.1109/JSSC.2017.2767705}}

@ARTICLE{ieeesensors19-opt-flow,
  author={Park, Seokjun and Lee, Kyuseok and Song, Hyunsoo and Cho, Jihyun and Park, Sung-Yun and Yoon, Euisik},
  journal={IEEE Sensors Journal}, 
  title={Low-Power, Bio-Inspired Time-Stamp-Based 2-D Optic Flow Sensor for Artificial Compound Eyes of Micro Air Vehicles}, 
  year={2019},
  volume={19},
  number={24},
  pages={12059-12068},
  doi={10.1109/JSEN.2019.2938559}}

@inproceedings{leca,
author = {Ma, Tianrui and Boloor, Adith Jagadish and Yang, Xiangxing and Cao, Weidong and Williams, Patrick and Sun, Nan and Chakrabarti, Ayan and Zhang, Xuan},
title = {LeCA: In-Sensor Learned Compressive Acquisition for Efficient Machine Vision on the Edge},
year = {2023},
isbn = {9798400700958},
publisher = {Association for Computing Machinery},
address = {New York, NY, USA},
url = {https://doi.org/10.1145/3579371.3589089},
doi = {10.1145/3579371.3589089},
booktitle = {Proceedings of the 50th Annual International Symposium on Computer Architecture},
articleno = {54},
numpages = {14},
location = {Orlando, FL, USA},
series = {ISCA '23}
}

@INPROCEEDINGS{cis-140gops,
  author={Yamazaki, Tomohiro and Katayama, Hironobu and Uehara, Shuji and Nose, Atsushi and Kobayashi, Masatsugu and Shida, Sayaka and Odahara, Masaki and Takamiya, Kenichi and Hisamatsu, Yasuaki and Matsumoto, Shizunori and Miyashita, Leo and Watanabe, Yoshihiro and Izawa, Takashi and Muramatsu, Yoshinori and Ishikawa, Masatoshi},
  booktitle={2017 IEEE International Solid-State Circuits Conference (ISSCC)}, 
  title={4.9 A 1ms high-speed vision chip with 3D-stacked 140GOPS column-parallel PEs for spatio-temporal image processing}, 
  year={2017},
  volume={},
  number={},
  pages={82-83},
  doi={10.1109/ISSCC.2017.7870271}}

@inproceedings{hogeye,
author = {Ma, Tianrui and Cao, Weidong and Qiao, Fei and Chakrabarti, Ayan and Zhang, Xuan},
title = {HOGEye: Neural Approximation of HOG Feature Extraction in RRAM-Based 3D-Stacked Image Sensors},
year = {2022},
isbn = {9781450393546},
publisher = {Association for Computing Machinery},
address = {New York, NY, USA},
url = {https://doi.org/10.1145/3531437.3539706},
doi = {10.1145/3531437.3539706},
booktitle = {Proceedings of the ACM/IEEE International Symposium on Low Power Electronics and Design},
articleno = {10},
numpages = {6},
location = {Boston, MA, USA},
series = {ISLPED '22}
}

@INPROCEEDINGS{redeye,
  author={LiKamWa, Robert and Hou, Yunhui and Gao, Yuan and Polansky, Mia and Zhong, Lin},
  booktitle={2016 ACM/IEEE 43rd Annual International Symposium on Computer Architecture (ISCA)}, 
  title={RedEye: Analog ConvNet Image Sensor Architecture for Continuous Mobile Vision}, 
  year={2016},
  volume={},
  number={},
  pages={255-266},
  doi={10.1109/ISCA.2016.31}}

@INPROCEEDINGS{eudoxus,
  author={Gan, Yiming and Bo, Yu and Tian, Boyuan and Xu, Leimeng and Hu, Wei and Liu, Shaoshan and Liu, Qiang and Zhang, Yanjun and Tang, Jie and Zhu, Yuhao},
  booktitle={2021 IEEE International Symposium on High-Performance Computer Architecture (HPCA)}, 
  title={Eudoxus: Characterizing and Accelerating Localization in Autonomous Machines Industry Track Paper}, 
  year={2021},
  volume={},
  number={},
  pages={827-840},
  doi={10.1109/HPCA51647.2021.00074}}

@ARTICLE{navion,
  author={Suleiman, Amr and Zhang, Zhengdong and Carlone, Luca and Karaman, Sertac and Sze, Vivienne},
  journal={IEEE Journal of Solid-State Circuits}, 
  title={Navion: A 2-mW Fully Integrated Real-Time Visual-Inertial Odometry Accelerator for Autonomous Navigation of Nano Drones}, 
  year={2019},
  volume={54},
  number={4},
  pages={1106-1119},
  doi={10.1109/JSSC.2018.2886342}}

@inproceedings{archytas,
author = {Liu, Weizhuang and Yu, Bo and Gan, Yiming and Liu, Qiang and Tang, Jie and Liu, Shaoshan and Zhu, Yuhao},
title = {Archytas: A Framework for Synthesizing and Dynamically Optimizing Accelerators for Robotic Localization},
year = {2021},
isbn = {9781450385572},
publisher = {Association for Computing Machinery},
address = {New York, NY, USA},
url = {https://doi.org/10.1145/3466752.3480077},
doi = {10.1145/3466752.3480077},
booktitle = {MICRO-54: 54th Annual IEEE/ACM International Symposium on Microarchitecture},
pages = {479–493},
numpages = {15},
location = {Virtual Event, Greece},
series = {MICRO '21}
}

@INPROCEEDINGS{autopilot,
  author={Krishnan, Srivatsan and Wan, Zishen and Bhardwaj, Kshitij and Whatmough, Paul and Faust, Aleksandra and Neuman, Sabrina and Wei, Gu-Yeon and Brooks, David and Reddi, Vijay Janapa},
  booktitle={2022 55th IEEE/ACM International Symposium on Microarchitecture (MICRO)}, 
  title={Automatic Domain-Specific SoC Design for Autonomous Unmanned Aerial Vehicles}, 
  year={2022},
  volume={},
  number={},
  pages={300-317},
  doi={10.1109/MICRO56248.2022.00033}}

@article{arch-av-asplos,
author = {Lin, Shih-Chieh and Zhang, Yunqi and Hsu, Chang-Hong and Skach, Matt and Haque, Md E. and Tang, Lingjia and Mars, Jason},
title = {The Architectural Implications of Autonomous Driving: Constraints and Acceleration},
year = {2018},
issue_date = {February 2018},
publisher = {Association for Computing Machinery},
address = {New York, NY, USA},
volume = {53},
number = {2},
issn = {0362-1340},
url = {https://doi.org/10.1145/3296957.3173191},
doi = {10.1145/3296957.3173191},
journal = {SIGPLAN Not.},
month = mar,
pages = {751–766},
numpages = {16}
}

@INPROCEEDINGS{fpga-robo-cicc,
  author={Liu, Qiang and Wan, Zishen and Yu, Bo and Liu, Weizhuang and Liu, Shaoshan and Raychowdhury, Arijit},
  booktitle={2022 IEEE Custom Integrated Circuits Conference (CICC)}, 
  title={An Energy-Efficient and Runtime-Reconfigurable FPGA-Based Accelerator for Robotic Localization Systems}, 
  year={2022},
  volume={},
  number={},
  pages={01-02},
  doi={10.1109/CICC53496.2022.9772870}}

@ARTICLE{robovisio,
  author={Zhang, Qirui and Fan, Zichen and An, Hyochan and Wang, Zhehong and Li, Ziyun and Wang, Guanru and Abillama, Pierre and Kim, Hun-Seok and Blaauw, David and Sylvester, Dennis},
  journal={IEEE Journal of Solid-State Circuits}, 
  title={RoboVisio: A Micro-Robot Vision Domain-Specific SoC for Autonomous Navigation Enabling Fully-on-Chip Intelligence via 2-MB eMRAM}, 
  year={2024},
  volume={59},
  number={8},
  pages={2644-2658},
  doi={10.1109/JSSC.2024.3368350}}

@misc{orb-soc-slam-fpga,
      title={ORB-based SLAM accelerator on SoC FPGA}, 
      author={Vibhakar Vemulapati and Deming Chen},
      year={2022},
      eprint={2207.08405},
      archivePrefix={arXiv},
      primaryClass={eess.IV},
      url={https://arxiv.org/abs/2207.08405}, 
}

@INPROCEEDINGS{robo-vis-soc-qirui,
  author={Zhang, Qirui and An, Hyochan and Fan, Zichen and Wang, Zhehong and Li, Ziyun and Wang, Guanru and Kim, Hun-Seok and Blaauw, David and Sylvester, Dennis},
  booktitle={2022 IEEE Symposium on VLSI Technology and Circuits (VLSI Technology and Circuits)}, 
  title={A 22nm 3.5TOPS/W Flexible Micro-Robotic Vision SoC with 2MB eMRAM for Fully-on-Chip Intelligence}, 
  year={2022},
  volume={},
  number={},
  pages={72-73},
  doi={10.1109/VLSITechnologyandCir46769.2022.9830340}}

@inproceedings{eslam,
author = {Liu, Runze and Yang, Jianlei and Chen, Yiran and Zhao, Weisheng},
title = {eSLAM: An Energy-Efficient Accelerator for Real-Time ORB-SLAM on FPGA Platform},
year = {2019},
isbn = {9781450367257},
publisher = {Association for Computing Machinery},
address = {New York, NY, USA},
url = {https://doi.org/10.1145/3316781.3317820},
doi = {10.1145/3316781.3317820},
booktitle = {Proceedings of the 56th Annual Design Automation Conference 2019},
articleno = {193},
numpages = {6},
location = {Las Vegas, NV, USA},
series = {DAC '19}
}

@inproceedings{orianna,
author = {Hao, Yuhui and Gan, Yiming and Yu, Bo and Liu, Qiang and Han, Yinhe and Wan, Zishen and Liu, Shaoshan},
title = {ORIANNA: An Accelerator Generation Framework for Optimization-based Robotic Applications},
year = {2024},
isbn = {9798400703850},
publisher = {Association for Computing Machinery},
address = {New York, NY, USA},
url = {https://doi.org/10.1145/3620665.3640379},
doi = {10.1145/3620665.3640379},
booktitle = {Proceedings of the 29th ACM International Conference on Architectural Support for Programming Languages and Operating Systems, Volume 2},
pages = {813–829},
numpages = {17},
location = {La Jolla, CA, USA},
series = {ASPLOS '24}
}

@ARTICLE{pi-ba,
  author={Liu, Qiang and Qin, Shuzhen and Yu, Bo and Tang, Jie and Liu, Shaoshan},
  journal={IEEE Transactions on Computers}, 
  title={$\pi$-BA: Bundle Adjustment Hardware Accelerator Based on Distribution of 3D-Point Observations}, 
  year={2020},
  volume={69},
  number={7},
  pages={1083-1095},
  doi={10.1109/TC.2020.2984611}}

@inproceedings{slimslam,
author = {Behroozi, Armand and Chen, Yuxiang and Fruchter, Vlad and Subramanian, Lavanya and Srikanth, Sriseshan and Mahlke, Scott},
title = {SlimSLAM: An Adaptive Runtime for Visual-Inertial Simultaneous Localization and Mapping},
year = {2024},
isbn = {9798400703867},
publisher = {Association for Computing Machinery},
address = {New York, NY, USA},
url = {https://doi.org/10.1145/3620666.3651361},
doi = {10.1145/3620666.3651361},
booktitle = {Proceedings of the 29th ACM International Conference on Architectural Support for Programming Languages and Operating Systems, Volume 3},
pages = {900–915},
numpages = {16},
location = {La Jolla, CA, USA},
series = {ASPLOS '24}
}

@INPROCEEDINGS{cnn-slam-isscc,
  author={Li, Ziyun and Chen, Yu and Gong, Luyao and Liu, Lu and Sylvester, Dennis and Blaauw, David and Kim, Hun-Seok},
  booktitle={2019 IEEE International Solid-State Circuits Conference - (ISSCC)}, 
  title={An 879GOPS 243mW 80fps VGA Fully Visual CNN-SLAM Processor for Wide-Range Autonomous Exploration}, 
  year={2019},
  volume={},
  number={},
  pages={134-136},
  doi={10.1109/ISSCC.2019.8662397}}

@inproceedings{supernova,
author = {Kim, Seah and Hsiao, Roger and Nikolic, Borivoje and Demmel, James and Shao, Yakun Sophia},
title = {SuperNoVA: Algorithm-Hardware Co-Design for Resource-Aware SLAM},
year = {2025},
isbn = {9798400706981},
publisher = {Association for Computing Machinery},
address = {New York, NY, USA},
url = {https://doi-org.proxy.lib.umich.edu/10.1145/3669940.3707258},
doi = {10.1145/3669940.3707258},
booktitle = {Proceedings of the 30th ACM International Conference on Architectural Support for Programming Languages and Operating Systems, Volume 1},
pages = {1035–1051},
numpages = {17},
location = {Rotterdam, Netherlands},
series = {ASPLOS '25}
}

@INPROCEEDINGS{surf-acc-isscc13,
  author={Jeon, Dongsuk and Kim, Yejoong and Lee, Inhee and Zhang, Zhengya and Blaauw, David and Sylvester, Dennis},
  booktitle={2013 IEEE International Solid-State Circuits Conference Digest of Technical Papers}, 
  title={A 470mV 2.7mW feature extraction-accelerator for micro-autonomous vehicle navigation in 28nm CMOS}, 
  year={2013},
  volume={},
  number={},
  pages={166-167},
  doi={10.1109/ISSCC.2013.6487684}}

@article{xilinx-lk-optical-flow,
  title={Demystifying the Lucas-Kanade optical flow algorithm with Vivado HLS},
  author={Bagni, Daniele and Kannan, Pari and Neuendorffer, Stephen},
  journal={Tech. note XAPP1300. Xilinx},
  year={2017}
}

@INPROCEEDINGS{fpga-orb-icfpt17,
  author={Fang, Weikang and Zhang, Yanjun and Yu, Bo and Liu, Shaoshan},
  booktitle={2017 International Conference on Field Programmable Technology (ICFPT)}, 
  title={FPGA-based ORB feature extraction for real-time visual SLAM}, 
  year={2017},
  volume={},
  number={},
  pages={275-278},
  doi={10.1109/FPT.2017.8280159}}

@ARTICLE{vlsi20-orb,
  author={Sun, Rongdi and Qian, Jiuchao and Jose, Romero Hung and Gong, Zheng and Miao, Ruihang and Xue, Wuyang and Liu, Peilin},
  journal={IEEE Transactions on Very Large Scale Integration (VLSI) Systems}, 
  title={A Flexible and Efficient Real-Time ORB-Based Full-HD Image Feature Extraction Accelerator}, 
  year={2020},
  volume={28},
  number={2},
  pages={565-575},
  doi={10.1109/TVLSI.2019.2945982}}

@Article{fpga-orb-electronics22,
AUTHOR = {Wasala, Mateusz and Szolc, Hubert and Kryjak, Tomasz},
TITLE = {An Efficient Real-Time FPGA-Based ORB Feature Extraction for an UHD Video Stream for Embedded Visual SLAM},
JOURNAL = {Electronics},
VOLUME = {11},
YEAR = {2022},
NUMBER = {14},
ARTICLE-NUMBER = {2259},
URL = {https://www.mdpi.com/2079-9292/11/14/2259},
ISSN = {2079-9292},
DOI = {10.3390/electronics11142259}
}

@INPROCEEDINGS{fpl-multilevel-orb,
  author={Weberruss, Josh and Kleeman, Lindsay and Boland, David and Drummond, Tom},
  booktitle={2017 27th International Conference on Field Programmable Logic and Applications (FPL)}, 
  title={FPGA acceleration of multilevel ORB feature extraction for computer vision}, 
  year={2017},
  volume={},
  number={},
  pages={1-8},
  doi={10.23919/FPL.2017.8056856}}

@Article{sensors18-fpga-fast,
AUTHOR = {Huang, Jingjin and Zhou, Guoqing and Zhou, Xiang and Zhang, Rongting},
TITLE = {A New FPGA Architecture of FAST and BRIEF Algorithm for On-Board Corner Detection and Matching},
JOURNAL = {Sensors},
VOLUME = {18},
YEAR = {2018},
NUMBER = {4},
ARTICLE-NUMBER = {1014},
URL = {https://www.mdpi.com/1424-8220/18/4/1014},
PubMedID = {29597331},
ISSN = {1424-8220},
DOI = {10.3390/s18041014}
}

@InProceedings{harris-fpga,
author="Schulz, Victor Hugo
and Bombardelli, Felipe Gustavo
and Todt, Eduardo",
editor="Santos Os{\'o}rio, Fernando
and Sales Gon{\c{c}}alves, Rog{\'e}rio",
title="A Harris Corner Detector Implementation in SoC-FPGA for Visual SLAM",
booktitle="Robotics",
year="2016",
publisher="Springer International Publishing",
address="Cham",
pages="57--71",
isbn="978-3-319-47247-8"
}

@article{fpga-optical-flow-journal,
title = {An FPGA based high performance optical flow hardware design for computer vision applications},
journal = {Microprocessors and Microsystems},
volume = {37},
number = {3},
pages = {270-286},
year = {2013},
issn = {0141-9331},
doi = {https://doi.org/10.1016/j.micpro.2013.01.001},
url = {https://www.sciencedirect.com/science/article/pii/S0141933113000033},
author = {Gokhan Koray Gultekin and Afsar Saranli}
}

@Article{lk-horn-schunk-fpga,
AUTHOR = {Blachut, Krzysztof and Kryjak, Tomasz},
TITLE = {Real-Time Efficient FPGA Implementation of the Multi-Scale Lucas-Kanade and Horn-Schunck Optical Flow Algorithms for a 4K Video Stream},
JOURNAL = {Sensors},
VOLUME = {22},
YEAR = {2022},
NUMBER = {13},
ARTICLE-NUMBER = {5017},
URL = {https://www.mdpi.com/1424-8220/22/13/5017},
PubMedID = {35808512},
ISSN = {1424-8220},
DOI = {10.3390/s22135017}
}

@ARTICLE{6d-vision-jssc,
  author={Li, Ziyun and Wang, Jingcheng and Sylvester, Dennis and Blaauw, David and Kim, Hun Seok},
  journal={IEEE Journal of Solid-State Circuits}, 
  title={A 1920  $\times$  1080 25-Frames/s 2.4-TOPS/W Low-Power 6-D Vision Processor for Unified Optical Flow and Stereo Depth With Semi-Global Matching}, 
  year={2019},
  volume={54},
  number={4},
  pages={1048-1058},
  doi={10.1109/JSSC.2018.2885559}}

@INPROCEEDINGS{robo-computing-fpga,
  author={Wan, Zishen and Lele, Ashwin and Yu, Bo and Liu, Shaoshan and Wang, Yu and Reddi, Vijay Janapa and Hao, Cong and Raychowdhury, Arijit},
  booktitle={2022 IEEE 4th International Conference on Artificial Intelligence Circuits and Systems (AICAS)}, 
  title={Robotic Computing on FPGAs: Current Progress, Research Challenges, and Opportunities}, 
  year={2022},
  volume={},
  number={},
  pages={291-295},
  doi={10.1109/AICAS54282.2022.9869951}}

@INPROCEEDINGS{illixr,
  author={Huzaifa, Muhammad and Desai, Rishi and Grayson, Samuel and Jiang, Xutao and Jing, Ying and Lee, Jae and Lu, Fang and Pang, Yihan and Ravichandran, Joseph and Sinclair, Finn and Tian, Boyuan and Yuan, Hengzhi and Zhang, Jeffrey and Adve, Sarita V.},
  booktitle={2021 IEEE International Symposium on Workload Characterization (IISWC)}, 
  title={ILLIXR: Enabling End-to-End Extended Reality Research}, 
  year={2021},
  volume={},
  number={},
  pages={24-38},
  doi={10.1109/IISWC53511.2021.00014}}

@article{VI-localization-revisited_2019,
  author = {Simon Lynen and Bernhard Zeisl and Dror Aiger and Michael Bosse and Joel A. Hesch and Marc Pollefeys and Roland Siegwart and Torsten Sattler},
  title = {Large-scale, real-time visual-inertial localization revisited},
  journal = {CoRR},
  volume = {abs/1907.00338},
  year = {2019},
  url = {http://arxiv.org/abs/1907.00338},
  eprinttype = {arXiv},
  eprint = {1907.00338},
  bibsource = {dblp computer science bibliography, https://dblp.org}
}

@INPROCEEDINGS{mono-VI-for-AR_2017,
  author={Li, Peiliang and Qin, Tong and Hu, Botao and Zhu, Fengyuan and Shen, Shaojie},
  booktitle={2017 IEEE International Symposium on Mixed and Augmented Reality (ISMAR)}, 
  title={Monocular Visual-Inertial State Estimation for Mobile Augmented Reality}, 
  year={2017},
  volume={},
  number={},
  pages={11-21},
  doi={10.1109/ISMAR.2017.18}
}

@article{vio-p2-tutorial,
  title={Visual odometry: Part ii: Matching, robustness, optimization, and applications},
  author={Fraundorfer, Friedrich and Scaramuzza, Davide},
  journal={IEEE Robotics \& Automation Magazine},
  volume={19},
  number={2},
  pages={78--90},
  year={2012},
  publisher={IEEE}
}

@misc{av-data-pwr-problem, title={Self-driving cars use crazy amounts of power, and it’s becoming a problem}, url={https://www.wired.com/story/self-driving-cars-power-consumption-nvidia-chip/}, journal={Wired}, publisher={Conde Nast}, author={Stewart, Jack}, year={2018}, month={Feb}}

@misc{apple-vision-pro,
    author = {Apple Inc.},
    title = {{A}pple {V}ision {P}ro - {T}echnical {S}pecifications --- apple.com},
    howpublished = {\url{https://www.apple.com/apple-vision-pro/specs/}},
    year = {2024},
}

@misc{tesla-data, title={Tesla’s autopilot depends on a deluge of data}, url={https://spectrum.ieee.org/tesla-autopilot-data-deluge}, journal={IEEE Spectrum}, publisher={IEEE Spectrum}, author={Harris, Mark}, year={2022}, month={Nov}}

@InProceedings{fast_keypoint,
author="Rosten, Edward
and Drummond, Tom",
editor="Leonardis, Ale{\v{s}}
and Bischof, Horst
and Pinz, Axel",
title="Machine Learning for High-Speed Corner Detection",
booktitle="Computer Vision -- ECCV 2006",
year="2006",
publisher="Springer Berlin Heidelberg",
address="Berlin, Heidelberg",
pages="430--443",
isbn="978-3-540-33833-8"
}

@INPROCEEDINGS{gftt,
  author={Jianbo Shi and Tomasi},
  booktitle={1994 Proceedings of IEEE Conference on Computer Vision and Pattern Recognition}, 
  title={Good features to track}, 
  year={1994},
  volume={},
  number={},
  pages={593-600},
  doi={10.1109/CVPR.1994.323794}}

@inproceedings{lk-optical-flow,
  title={An iterative image registration technique with an application to stereo vision},
  author={Lucas, Bruce D and Kanade, Takeo},
  booktitle={IJCAI'81: 7th international joint conference on Artificial intelligence},
  volume={2},
  pages={674--679},
  year={1981}
}

@article{pyramidal-lk,
  title={Pyramidal implementation of the Affine Lucas Kanade feature tracker},
  author={Bouguet, Jean-Yves},
  journal={Intel Corporation-Microprocessor Research Labs, OpenCV Library},
  year={2000}
}

@InProceedings{hybvio,
    author    = {Seiskari, Otto and Rantalankila, Pekka and Kannala, Juho and Ylilammi, Jerry and Rahtu, Esa and Solin, Arno},
    title     = {HybVIO: Pushing the Limits of Real-Time Visual-Inertial Odometry},
    booktitle = {Proceedings of the IEEE/CVF Winter Conference on Applications of Computer Vision (WACV)},
    month     = {January},
    year      = {2022},
    pages     = {701-710}
}

@ARTICLE{vins-mono,
  author={Qin, Tong and Li, Peiliang and Shen, Shaojie},
  journal={IEEE Transactions on Robotics}, 
  title={VINS-Mono: A Robust and Versatile Monocular Visual-Inertial State Estimator}, 
  year={2018},
  volume={34},
  number={4},
  pages={1004-1020},
  doi={10.1109/TRO.2018.2853729}}

@inproceedings{ram2021rp,
  title={Rp-vio: Robust plane-based visual-inertial odometry for dynamic environments},
  author={Ram, Karnik and Kharyal, Chaitanya and Harithas, Sudarshan S and Krishna, K Madhava},
  booktitle={2021 IEEE/RSJ International Conference on Intelligent Robots and Systems (IROS)},
  pages={9198--9205},
  year={2021},
  organization={IEEE}
}

@article{euroc_mav,
author = {Burri, Michael and Nikolic, Janosch and Gohl, Pascal and Schneider, Thomas and Rehder, Joern and Omari, Sammy and Achtelik, Markus W and Siegwart, Roland}, 
title = {The EuRoC micro aerial vehicle datasets},
year = {2016}, 
doi = {10.1177/0278364915620033}, 
URL = {http://ijr.sagepub.com/content/early/2016/01/21/0278364915620033.abstract}, 
journal = {The International Journal of Robotics Research} 
}

@inproceedings{advio,
  title={ADVIO: An authentic dataset for visual-inertial odometry},
  author={Cort{\'e}s, Santiago and Solin, Arno and Rahtu, Esa and Kannala, Juho},
  booktitle={Proceedings of the European Conference on Computer Vision (ECCV)},
  pages={419--434},
  year={2018}
}

@inproceedings{hd1k,
  title={The hci benchmark suite: Stereo and flow ground truth with uncertainties for urban autonomous driving},
  author={Kondermann, Daniel and Nair, Rahul and Honauer, Katrin and Krispin, Karsten and Andrulis, Jonas and Brock, Alexander and Gussefeld, Burkhard and Rahimimoghaddam, Mohsen and Hofmann, Sabine and Brenner, Claus and others},
  booktitle={Proceedings of the IEEE Conference on Computer Vision and Pattern Recognition Workshops},
  pages={19--28},
  year={2016}
}

@INPROCEEDINGS{uzh-fpv,
  author={Delmerico, Jeffrey and Cieslewski, Titus and Rebecq, Henri and Faessler, Matthias and Scaramuzza, Davide},
  booktitle={2019 International Conference on Robotics and Automation (ICRA)}, 
  title={Are We Ready for Autonomous Drone Racing? The UZH-FPV Drone Racing Dataset}, 
  year={2019},
  volume={},
  number={},
  pages={6713-6719},
  doi={10.1109/ICRA.2019.8793887}}

@ARTICLE{stereo-processor-mav,
  author={Li, Ziyun and Dong, Qing and Saligane, Mehdi and Kempke, Benjamin and Gong, Luyao and Zhang, Zhengya and Dreslinski, Ronald and Sylvester, Dennis and Blaauw, David and Kim, Hun-Seok},
  journal={IEEE Journal of Solid-State Circuits}, 
  title={A 1920 $\times $ 1080 30-frames/s 2.3 TOPS/W Stereo-Depth Processor for Energy-Efficient Autonomous Navigation of Micro Aerial Vehicles}, 
  year={2018},
  volume={53},
  number={1},
  pages={76-90},
  doi={10.1109/JSSC.2017.2751501}}

@misc{mipi-latency,
  title = {The Impact of Higher Data Rate Requirements on MIPI CSI and MIPI DSI Designs},
  author = {Daellenbach, Brian and Takla, Ashraf},
  note  =  {\url{https://www.rambus.com/wp-content/uploads/2020/09/MIPI_DEVCON_Presentation_1_01.pdf}},
}

@INPROCEEDINGS{computing-energy,
  author={Horowitz, Mark},
  booktitle={2014 IEEE International Solid-State Circuits Conference Digest of Technical Papers (ISSCC)}, 
  title={1.1 Computing's energy problem (and what we can do about it)}, 
  year={2014},
  volume={},
  number={},
  pages={10-14},
  doi={10.1109/ISSCC.2014.6757323}}

@INPROCEEDINGS{8416835,
  author={Smith, James},
  booktitle={2018 ACM/IEEE 45th Annual International Symposium on Computer Architecture (ISCA)}, 
  title={Space-Time Algebra: A Model for Neocortical Computation}, 
  year={2018},
  volume={},
  number={},
  pages={289-300},
  doi={10.1109/ISCA.2018.00033}}

@misc{smith2022temporalcomputerorganization,
      title={Temporal Computer Organization}, 
      author={James E. Smith},
      year={2022},
      eprint={2201.07742},
      archivePrefix={arXiv},
      primaryClass={cs.NE},
      url={https://arxiv.org/abs/2201.07742}}

@inproceedings{10.1145/2897937.2898019,
author = {Madhavan, Advait and Sherwood, Timothy and Strukov, Dmitri},
title = {Energy efficient computation with asynchronous races},
year = {2016},
isbn = {9781450342360},
publisher = {Association for Computing Machinery},
address = {New York, NY, USA},
url = {https://doi.org/10.1145/2897937.2898019},
doi = {10.1145/2897937.2898019},
booktitle = {Proceedings of the 53rd Annual Design Automation Conference},
articleno = {108},
numpages = {6},
location = {Austin, Texas},
series = {DAC '16}
}

@inproceedings{trends-cis,
  title={Trends and developments in state-of-the-art cmos image sensors},
  author={Scott-Thomas, John},
  booktitle={2023 International Image Sensor Workshop},
  year={2023}
}

@ARTICLE{dps-4.0-hdr,
  author={Mori, Kazuya and Yasuda, Naoto and Miyauchi, Ken and Isozaki, Toshiyuki and Takayanagi, Isao and Nakamura, Junichi and Chien, Ho-Ching and Fu, Ken and Wuu, Shou-Gwo and Berkovich, Andrew and Chen, Song and Gao, Wei and Liu, Chiao},
  journal={IEEE Transactions on Electron Devices}, 
  title={A 4.0 $\mu$m Stacked Digital Pixel Sensor Operating in a Dual Quantization Mode for High Dynamic Range}, 
  year={2022},
  volume={69},
  number={6},
  pages={2957-2964},
  doi={10.1109/TED.2022.3164032}}

@ARTICLE{cis-gs-480fps,
  author={Oike, Yusuke and Akiyama, Kentaro and Hung, Luong D. and Niitsuma, Wataru and Kato, Akihiko and Sato, Mamoru and Kato, Yuri and Nakamura, Wataru and Shiroshita, Hiroshi and Sakano, Yorito and Kitano, Yoshiaki and Nakamura, Takuya and Toyama, Takayuki and Iwamoto, Hayato and Ezaki, Takayuki},
  journal={IEEE Journal of Solid-State Circuits}, 
  title={8.3 M-Pixel 480-fps Global-Shutter CMOS Image Sensor with Gain-Adaptive Column ADCs and Chip-on-Chip Stacked Integration}, 
  year={2017},
  volume={52},
  number={4},
  pages={985-993},
  doi={10.1109/JSSC.2016.2639741}}

@INPROCEEDINGS{cis-bsi-2.2,
  author={Park, Geunsook and Hsuing, Alan Chih-Wei and Mabuchi, Keiji and Yao, Jingming and Lin, Zhiqiang and Venezia, Vincent C. and Yu, Tongtong and Yang, Yu-Shen and Dai, Tiejun and Grant, Lindsay A.},
  booktitle={2019 IEEE International Electron Devices Meeting (IEDM)}, 
  title={A 2.2$\mu$m stacked back side illuminated voltage domain global shutter CMOS image sensor}, 
  year={2019},
  volume={},
  number={},
  pages={16.4.1-16.4.4},
  doi={10.1109/IEDM19573.2019.8993606}}

@inproceedings{dps-iisw21,
  title={An Extremely High-Speed and Low-Power Digital Pixel Sensor with Advanced Sensor Architecture},
  author={Chu, Myunglae and Seo, Min-Woong and Kim, Suksan and Jung, Hyun-Yong and Song, Jiyoun and Byun, Sung-Jae and Kim, Minkyung and Bae, Daehee and Lee, Junan and Kim, Sung-Yong and others},
  booktitle={International Image Sensor Workshop (IISW)},
  year={2021}
}

@INPROCEEDINGS{dps-vlsi-21,
  author={Seo, Min-Woong and Chu, Myunglae and Jung, Hyun-Yong and Kim, Suksan and Song, Jiyoun and Lee, Junan and Kim, Sung-Yong and Lee, Jongyeon and Byun, Sung-Jae and Bae, Daehee and Kim, Minkyung and Lee, Gwi-Deok and Shim, Heesung and Um, Changyong and Kim, Changhwa and Baek, In-Gyu and Kwon, Doowon and Kim, Hongki and Choi, Hyuksoon and Go, Jonghyun and Ahn, JungChak and Lee, Jaekyu and Moon, Changrok and Lee, Kyupil and Kim, Hyoung-Sub},
  booktitle={2021 Symposium on VLSI Technology}, 
  title={A 2.6 e-rms Low-Random-Noise, 116.2 mW Low-Power 2-Mp Global Shutter CMOS Image Sensor with Pixel-Level ADC and In-Pixel Memory}, 
  year={2021},
  volume={},
  number={},
  pages={1-2},
  doi={}}

@INPROCEEDINGS{deepscaletool,
  author={Sarangi, Satyabrata and Baas, Bevan},
  booktitle={2021 IEEE International Symposium on Circuits and Systems (ISCAS)}, 
  title={DeepScaleTool: A Tool for the Accurate Estimation of Technology Scaling in the Deep-Submicron Era}, 
  year={2021},
  volume={},
  number={},
  pages={1-5},
  doi={10.1109/ISCAS51556.2021.9401196}
}

@INPROCEEDINGS{xsfq,
  author={Tzimpragos, Georgios and Volk, Jennifer and Wynn, Alex and Smith, James E. and Sherwood, Timothy},
  booktitle={2021 ACM/IEEE 48th Annual International Symposium on Computer Architecture (ISCA)}, 
  title={Superconducting Computing with Alternating Logic Elements}, 
  year={2021},
  volume={},
  number={},
  pages={651-664},
  doi={10.1109/ISCA52012.2021.00057}}

\appendix

\newpage
\section{Artifact Appendix}

%%%%%%%%%%%%%%%%%%%%%%%%%%%%%%%%%%%%%%%%%%%%%%%%%%%%%%%%%%%%%%%%%%%%%
\subsection{Abstract}

The artifact includes the code for \textsc{SEAL}’s VIO vision frontend simulator. This frontend is integrated into HybVIO and VINS-Mono, two state-of-the-art VIO frameworks, and evaluated on the EuRoC dataset. It also includes an evaluation of the frontend’s tracking performance on the HD1K dataset, which features high-frame-rate optical flow data. To facilitate reproducibility, the artifact provides three Docker containers, each with self-contained instructions and scripts to download the required datasets, build the simulator, and run the experiments.

\subsection{Artifact check-list (meta-information)}

{\small
\begin{itemize}
  \item {\bf Datasets:} EuRoC~\cite{euroc_mav}, HD1K~\cite{hd1k}
  \item {\bf Run-time environment:} Linux
  \item {\bf Hardware:} x86 Machine
  \item {\bf Metrics:} Root Mean Square Absolute Trajectory Error (RMS ATE), End-Point Error (EPE) 
  \item {\bf Output:} Results for Tables~\ref{tab:comp-acc}--\ref{tab:hd1k-opt-flow}
  \item {\bf How much disk space required?:} $\sim$100~GB 
  \item {\bf How much time is needed to prepare workflow?:} 3--4 hours
  \item {\bf How much time is needed to complete experiments?:} 6--8 hours
  \item {\bf Publicly available?:} Yes
  \item {\bf Code licenses?:} GPL v3.0
  \item {\bf Archived?:} Yes
\end{itemize}
}

%%%%%%%%%%%%%%%%%%%%%%%%%%%%%%%%%%%%%%%%%%%%%%%%%%%%%%%%%%%%%%%%%%%%%
\subsection{Description}

\subsubsection{How to access}
The artifact is available at: \url{https://doi.org/10.5281/zenodo.15314015}.

\subsubsection{Hardware Dependencies}
The artifact can be executed on standard x86 Linux machines.

\subsubsection{Software Dependencies}
The only required software is Docker.

\subsubsection{Datasets}
The artifact is evaluated using the EuRoC~\cite{euroc_mav} and HD1K~\cite{hd1k} datasets. Scripts to automatically download these datasets are included in the artifact.

%%%%%%%%%%%%%%%%%%%%%%%%%%%%%%%%%%%%%%%%%%%%%%%%%%%%%%%%%%%%%%%%%%%%%
\subsection{Installation}

{\noindent\texttt{\$ wget \href{https://zenodo.org/records/15314015/files/Mad-PCLs/SEAL-v1.0.zip}{\nolinkurl{https://zenodo.org/records/15314015/files/Mad-PCLs/SEAL-v1.0.zip}}}

\noindent\texttt{\$ unzip SEAL-v1.0.zip}
}

%%%%%%%%%%%%%%%%%%%%%%%%%%%%%%%%%%%%%%%%%%%%%%%%%%%%%%%%%%%%%%%%%%%%%
\subsection{Experiment workflow}
The README file provides step-by-step instructions for setting up the artifact and reproducing the results presented in the paper:

\begin{enumerate} 
\item Review the README to familiarize yourself with the structure of the artifact. 
\item Follow the instructions to build and run the \textsc{SEAL} HybVIO Docker container, and reproduce the HybVIO results shown in Table~\ref{tab:comp-acc} and Table~\ref{tab:edge-threshold}. 
\item Build and run the \textsc{SEAL} VINS-Mono Docker container to reproduce the VINS-Mono results in Table~\ref{tab:comp-acc}. 
\item Build and run the SEAL HD1K Optical Flow Docker container to reproduce the results in Table~\ref{tab:hd1k-opt-flow}. 
\end{enumerate}

%%%%%%%%%%%%%%%%%%%%%%%%%%%%%%%%%%%%%%%%%%%%%%%%%%%%%%%%%%%%%%%%%%%%%
\subsection{Evaluation and expected results}

The artifact includes scripts to run \textsc{SEAL}’s VIO and optical flow simulators, enabling reproduction of the accuracy results from Tables~\ref{tab:comp-acc},~\ref{tab:edge-threshold}, and~\ref{tab:hd1k-opt-flow}. Slight differences may be observed for VINS-Mono in Table~\ref{tab:comp-acc}, due to the framework’s non-determinism.

%%%%%%%%%%%%%%%%%%%%%%%%%%%%%%%%%%%%%%%%%%%%%%%%%%%%%%%%%%%%%%%%%%%%%
\subsection{Experiment customization}
The experiments can be customized by adjusting SEAL’s vision frontend parameters, as well as the parameters in the experiment scripts. SEAL’s vision frontend parameters are stored in a YAML file (\texttt{seal\_params.yaml}). Since the performance of VIO algorithms is highly sensitive to parameter tuning, we encourage interested researchers to experiment with different configurations to explore the trade-offs between accuracy, latency, and hardware efficiency.

\end{document}